\documentclass[11pt,a4paper]{article}

\usepackage[T1]{fontenc}
\usepackage{newtxtext,newtxmath}

\usepackage{microtype}
\usepackage[american]{babel}
\usepackage{csquotes}
\usepackage[
    backend=biber,
    style=apa,
    natbib=true
]{biblatex}

\usepackage{enumitem}
\usepackage{placeins}
\usepackage{graphicx}
\usepackage{float}
\usepackage{caption}
\usepackage{setspace}

\usepackage{amsmath}
\usepackage{longtable}
\usepackage{array}
\usepackage[table]{xcolor}

\newcolumntype{C}[1]{>{\centering\arraybackslash}p{#1}}
\newcolumntype{L}[1]{>{\raggedright\arraybackslash}p{#1}}

\usepackage{subcaption}

\usepackage[margin=1in]{geometry}

\usepackage{authblk}

\definecolor{caslink}{RGB}{47,79,79}

\usepackage{hyperref}
\hypersetup{
    colorlinks=true,
    linkcolor=caslink,
    citecolor=caslink,
    urlcolor=caslink
}

\usepackage{draftwatermark}
\SetWatermarkText{Author Draft}
\SetWatermarkAngle{45}
\SetWatermarkLightness{0.90}
\SetWatermarkFontSize{3.8cm}
\SetWatermarkScale{1}

\title{Human or AI? Partner identity and social-relational differences in collaboration}

\author[1]{Jianan Zhou\thanks{
\textbf{Correspondence:} Correspondence concerning this article should be addressed to Jianan Zhou, Dyson School of Design Engineering, Imperial College London, London, UK. Emails: jianan.zhou22@imperial.ac.uk; zjnnnjz@gmail.com.
}}

\author[2]{Ranya Aloufi}
\author[3]{Rongxuan Li}
\author[1]{David Boyle}
\author[1]{Talya Porat}
\author[1]{Nejra van Zalk}

\affil[1]{Dyson School of Design Engineering, Imperial College London, London, UK}
\affil[2]{Applied College, Taibah University, Medina, Saudi Arabia}
\affil[3]{Independent Researcher, London, UK}

\date{}

\begin{document}

\maketitle

\begin{abstract}
This study investigated human collaboration with an LLM-powered chatbot, presented either as a transparently disclosed AI partner or as a purported human partner, in the NASA Moon Survival Task. A one-way between-subjects design (\textit{N} = 241) was employed to examine whether participants' responses were influenced by partner identity (AI vs. human). Specifically, the collaboration process, objective task performance, subjective collaboration experience, and perceptions of the partner were evaluated. Results showed that partner identity influenced how collaboration was socially conducted more than whether it functioned effectively or was experienced positively. While task-relevant collaborative behaviours did not differ significantly, participants in the AI condition engaged less in relational maintenance than those in the human condition. No significant differences emerged in task performance improvement or subjective collaboration experience, both with substantial Bayesian support for the null effects of partner identity. The overall effect of partner identity on perceptions of the partner was also not significant. Bayesian analyses provided substantial support for null effects on trust, perceived closeness, and perceived competence, while evidence for perceived warmth remained ambiguous. Exploratory moderation analyses further suggested that the social-relational effects of partner identity varied with AI-related orientation, agreeableness, and self-reported attention allocation during collaboration. Overall, the study offers theoretical insights into human--agent collaboration and practical implications for the design of agent collaborators.
\end{abstract}


\setstretch{1.2}

\section{Introduction}
Advances in generative AI (GenAI), particularly large language models (LLMs), have substantially transformed the landscape of human--agent interaction. Unlike earlier artificial agents, which were often constrained by scripted responses, limited adaptability, and narrow task-specific functionality, LLMs are capable of engaging in open-ended, context-aware, and linguistically rich exchanges \parencite{zhang_survey_2025}. These enhanced capabilities position LLM-powered agents as a promising class of collaborative partners, one that can flexibly contribute to a wide range of joint activities, adapt to the communicative demands of the interaction, and engage with the substance of a shared task in ways that were less feasible for earlier agents \parencite{zou_llm-based_2026, wu_your_2024, liu_effect_2024}.  As such, LLM-powered agents offer expanded possibilities for human--agent collaboration across professional and everyday settings, ranging from medicine, finance, and scientific research to education, daily assistance, and leisure activities \parencite{peykani_versatility_2026, vaccaro_when_2024, zou_llm-based_2026}.

While these agents are ontologically distinct from humans, rapid technological developments have enabled them to occupy roles analogous to those of humans and achieve human-like performance. This raises a key question: can agent collaborators elicit psychological and behavioural responses comparable to those elicited by human collaborators? A recent meta-analysis synthesised comparative research on human--agent and human--human interactions between 2000 and 2024 and quantified the effects of partner type (agent vs. human; hereafter, \textit{partner effects}) on human responses \parencite{zhou_systematic_2026}. This work demonstrated that individuals' social alignment, trust in partners, personal agency, task performance, and interaction experiences were generally comparable when interacting with agents vs. humans, providing cross-context evidence for the convergence of functional behaviours and interaction experiences \parencite{zhou_systematic_2026}. These findings concern several aspects central to task-oriented collaboration, the success of which involves coordinating behaviour, trusting partners, maintaining personal agency, and contributing to the joint activity while incorporating partners' contributions, alongside a satisfactory subjective experience of the interaction \parencite{hoegl_teamwork_2001, salas_is_2005, loehr_sense_2022, bedwell_collaboration_2012}. Human responses during instrumental engagement with artificial agents may thus be comparable to those observed in human--human interaction. However, this meta-analysis focused on studies involving pre-GenAI agents. It is unclear whether functional and experiential convergence remains for LLM-powered agents, given that their advanced capabilities and forms of autonomy may introduce new interactional and response patterns.

\subsection{Partner identity in human--agent vs. human--human collaboration}
A growing body of research has compared collaboration with LLM-powered agents vs. human partners, yielding mixed findings. Several studies have reported significant differences. \textcite{tey_people_2024}, for example, found that participants collaborating with an AI-framed partner differed from those collaborating with a human-framed partner on most conversational variables examined, such as instrumentality, responsiveness, and affect, despite both partners being powered by GPT-4. \textcite{ju_collaborating_2025} found that participants teaming with GPT-4o-powered agents engaged in more task-oriented and less interpersonal communication than those teaming with another human and delegated more work to their partner. Differences have also emerged in creative collaboration; compared with human--human dyads, human--ChatGPT dyads showed lower creativity and confidence on divergent-thinking tasks \parencite{tang_who_2025}, but greater fluency and flexibility alongside lower originality on mathematical creativity tasks \parencite{liu_who_2025}. Other findings instead suggest similarity between human--agent and human--human collaboration. Despite the conversational differences observed by \textcite{tey_people_2024}, the quality of the collaboration outputs did not differ significantly. \textcite{ju_collaborating_2025} found different patterns of communication and task contribution between human--agent and human--human teams, yet the advertisements they produced showed no significant difference in real-world performance. \textcite{chen_when_2025} further showed that participants did not differ in communication perceptions, perceived team performance, or trust when teaming with DeepSeek vs. another human.

Extant evidence remains largely mixed and leaves unresolved the extent to which the agent--human distinction itself accounts for observed partner effects. In many comparisons, partner type varies alongside other characteristics, as agent and human partners may differ in their behaviour, capabilities, communicative style, or patterns of contribution \parencite{ju_collaborating_2025, tang_who_2025, liu_who_2025, chen_when_2025}. Therefore, observed differences may reflect these observable distinctions rather than partner identity itself---that is, the ontological category of the partner as an artificial agent or human \parencite{tanguy_human_2025}. If differences in collaboration primarily reflect observable distinctions, they may diminish as agents become more behaviourally and functionally comparable to humans. By contrast, if such differences arise from partner identity, they may persist or even become more salient as artificial agents become increasingly capable.

Focusing on partner identity is of increasing practical relevance as artificial agents become more capable of mimicking human behaviour, particularly in online interactions where visual or embodied cues are limited or absent. Even when such cues are available, advances in synthetic media and embodied AI may make them less reliable indicators of whether an interaction partner is artificial or human \parencite{nightingale_ai-synthesized_2022, ivory_human_2026, ivanova_for_2020}. Under these conditions, partner identity may become an increasingly salient basis for distinguishing otherwise behaviourally similar partners. From a social-categorisation perspective, identifying a partner as artificial or human may itself shape how that partner is perceived and responded to \parencite{seaborn_social_2025}. Isolating the effect of partner identity can therefore help determine whether the agent--human distinction continues to influence collaboration when other observable differences are minimised.

\subsection{Collaboration and partner perceptions}
Collaboration is not captured by task performance alone. It unfolds through an interactional process in which partners exchange information, coordinate contributions, and maintain the interaction while working towards a shared goal \parencite{bedwell_collaboration_2012}. Beyond this process, collaboration has a functional consequence, concerning the extent to which individuals incorporate the partner's contributions to improve task performance; it also has an experiential consequence, concerning how the collaboration is subjectively evaluated and experienced \parencite{barron_when_2003, hoegl_teamwork_2001}. These process, functional, and experiential levels are related but conceptually distinct \parencite{kozlowski_enhancing_2006, lepine_meta-analysis_2008}. Differences in how collaboration is conducted need not translate into differences in task performance, just as comparable performance does not necessarily imply that the collaboration is experienced in a similar way. Emerging evidence suggests that partner identity may not affect these levels uniformly. Holding partner behaviour or source constant, AI vs. human identity has been found to influence how individuals communicate and collaborate \parencite{qin_covert_2026, tey_people_2024}. Effects on outcomes \parencite{qin_covert_2026} and subjective evaluations of collaboration \parencite{munyaka_decision_2023} have also been observed. By contrast, other research has reported no significant effects of partner identity on collaborative behaviour or outcomes \parencite{mutzner_bounded_2026}. Analysing these levels of collaboration together is important for determining not simply whether partner identity matters, but where within collaboration its influence emerges.

Partner identity may also shape how individuals evaluate the partner socially. \citeauthor{zhou_systematic_2026}'s (\citeyear{zhou_systematic_2026}) meta-analysis found that pre-GenAI agents were generally perceived as less likeable and competent than humans, while subjective trust and perceived partner relational qualities showed no significant partner effect, although the synthesised studies typically did not isolate partner identity. Among studies involving LLM-based agents, \textcite{yin_ai_2024}, for example, found that AI identity reduced perceived understanding and connection to the partner, whereas \textcite{szczuka_10_2025} found no significant effect of partner identity on perceived closeness or romantic interest. Even within instrumental, task-oriented collaboration, the interaction retains a social-relational character, involving perceptions of the partner's social intentions, judgements about whether the partner is worthy of reliance, and a sense of relational connection \parencite{salas_measuring_2015, feitosa_measuring_2020, mckee_warmth_2024}. Examining partner perceptions, such as perceived warmth, trust, and closeness, alongside the three levels of collaboration can thus reveal whether any influence of partner identity extends beyond the collaboration process and its functional and experiential outcomes to how the collaborator is socially evaluated.

\subsection{Individual differences in responses to partner identity}
\citeauthor{zhou_systematic_2026}'s (\citeyear{zhou_systematic_2026}) meta-analysis revealed high effect-size heterogeneity in partner effects on most subjective responses, including social perceptions of partners, subjective trust, and interaction experiences. While the meta-regressions explained some of this variation, considerable heterogeneity remained. Individual-level differences may represent one source of this unexplained variation \parencite{lombard_social_2021}. For the current study, the same identity cue may differ in salience or meaning depending on how individuals attend to the interaction and who they are.

Media Equation Theory posits that individuals respond socially to computers and media technologies as they would to other humans \parencite{reeves_media_1996, nass_computers_1994}. Such social responses have been explained through \textit{mindlessness}, a form of passive information processing that relies on pre-established categories/distinctions and scripts without conscious adaptation, in contrast to \textit{mindfulness}, which involves consciously adapting to new contexts and information \parencite{xu_deep_2022, nass_machines_2000, langer_matters_1992}. The Threshold Model of Social Influence proposes a related distinction: when behaviour appears equally realistic, individuals show comparable automatic responses regardless of whether they believe they are interacting with agent or human partners in virtual settings, whereas deliberate responses differ depending on partner identity \parencite{bailenson_interpersonal_2003}. These theoretical accounts point to the relevance of different forms of cognitive processing in social responses to artificial agents, suggesting that cognitive engagement may shape human responses in human--agent interaction. This study thus examined participants' attention allocation during collaboration (i.e., the direction of cognitive engagement) as a potential moderator of the effects of partner identity. In task-oriented collaboration, attention may be directed primarily towards the partner and the interaction or towards completing the task. Drawing on \citeauthor{fiske_continuum_1990}'s (\citeyear{fiske_continuum_1990}) continuum model of impression formation, greater attention to the partner and interaction may increase the salience of behaviour-specific, individuating information and provide a richer basis for responding to and evaluating the partner, whereas a stronger task focus may instead increase reliance on category-based information. Accordingly, responses to partner identity may depend on how much attention individuals allocate to the partner and interaction relative to the task during collaboration.

In addition to attention allocation, user characteristics may shape responses to partner identity through attitudes, prior experience, and social tendencies that individuals bring to the collaboration. Empirical evidence suggests that AI-related orientation may moderate the effects of partner identity, though most studies have examined evaluations of AI- vs. human-sourced information, advice, or other outputs without involving direct interactions. Attitudes towards AI have been shown to moderate evaluations of content attributed to AI vs. human sources \parencite{bellaiche_humans_2023, lim_effect_2024}. Familiarity with and frequency of AI use have similarly moderated responses to decision processes managed by AI vs. humans, and to human activities conducted with vs. without AI assistance \parencite{chen_when_2026, chen_impact_2025, gonzalez_allying_2022}. Moreover, dispositional traits may moderate the effects of partner identity. Collaborative disposition, which reflects individual differences in general preferences for teamwork, may shape how individuals engage in collaboration \parencite{kilcullen_does_2023}. \textcite{bendell_individual_2024} found that team profiles partly incorporating preferences for teamwork and concern for the group interacted with advisor type (agent vs. human vs. no advisor) in predicting tool use for team coordination and overall performance. Personality traits have also been examined as moderators of responses to agent vs. human partners, though with mixed evidence \parencite{upadhyaya_bot_2023, nielsen_sharing_2022, borthakur_personality_2026}. Demographic characteristics are another set of potential moderators. Evidence from primary studies has shown moderating effects of age, gender, and country of residence \parencite{karpus_human_2025, bazazi_ais_2025, davila_gender_2025, lanz_employees_2024}, while evidence for race or ethnicity appears to be more limited and context-dependent \parencite{bedemariam_roles_2023}.

Accordingly, the current study examined several user characteristics as potential moderators. AI-related orientation included attitudes towards AI, AI knowledge, LLM usage frequency and satisfaction. Dispositional traits included collaborative disposition and Big Five personality traits. Demographic characteristics included age, sex, country of residence, and ethnicity. In addition to being examined as moderators, these user characteristics were also considered as covariates. Treating them as moderators places the study at the intersection of experimental and observational approaches \parencite{gerber_field_2012}. These user characteristics are observed (not randomly assigned), introducing the possibility of confounding due to their non-orthogonality with the disturbance. Covariate adjustment can help to control for confounding effects and reduce variance, thereby improving the precision of results \parencite{kam_at_2017}.

\subsection{The current study}
The current study investigated whether partner identity influences the three levels of collaboration and related perceptions of the partner. To examine the effect of partner identity (AI vs. human), an LLM-powered chatbot was presented either as a transparently disclosed AI partner or as a purported fellow human participant. The two conditions used matched model configurations, differing only in identity disclosure and identity-related instructions. The partner was positioned as a peer, not an expert, assistant, or adviser, to minimise potential confounding from differences in authority, expected expertise, and task responsibility. The NASA Moon Survival Task \parencite{hall_effects_1970} was employed to probe collaborative decision-making. This task provided a bounded yet open-ended setting in which collaboration could be examined in terms of how participants engaged with the partner, how they incorporated the partner's contribution, how the collaboration was experienced, and how the partner was socially evaluated. Specifically, five research questions were addressed:

\begin{itemize}[nosep]
	\item \textbf{RQ1:} Does partner identity have an impact on the collaboration process?
	\item \textbf{RQ2:} Does partner identity have an impact on changes in task performance from before to after collaboration?
	\item \textbf{RQ3:} Does partner identity have an impact on subjective collaboration experience?
	\item \textbf{RQ4:} Does partner identity have an impact on perceptions of the partner?
	\item \textbf{RQ5:} Does the impact of partner identity vary by user characteristics or attention allocation during collaboration?
\end{itemize}

\section{Methods}
An online experiment was conducted to answer these research questions, involving a collaborative decision-making task (i.e., the NASA Moon Survival Task) and associated questionnaires. The study was not preregistered, but its design was documented in a work-in-progress publication \parencite{zhou_human-ai_2025} before data collection began. The study received ethical approval from the institutional research ethics committee. All participants provided digital informed consent prior to participation.

\subsection{Task and procedure}
The study employed a one-way between-subjects design with two conditions, both involving interaction with an LLM-powered chatbot: (1) \textbf{AI condition:} participants were told that they were interacting with an AI; (2) \textbf{human condition:} participants were led to believe that they were interacting with another human participant. Notably, the condition labels refer to the partner identity presented to participants, rather than to the actual entity with which participants collaborated.

In the AI condition, participants were informed before the task that their collaborative partner was an AI system. In the human condition, participants were instructed that their collaborative partner was another human participant logged on at the same time, and were unaware that they were interacting with an LLM-powered chatbot. This employed deception and withholding-disclosure strategies used in previous studies \parencite[e.g.,][]{russo_how_2021, yin_ai_2024, zhou_humans_2024, liu_chatbots_2024}.

The NASA Moon Survival Task \parencite{hall_effects_1970} was employed as the collaborative decision-making task. Participants first ranked 15 survival items individually. They then were randomly assigned to collaborate with either an AI-disclosed or a human-framed partner on the task. Participants engaged in unstructured, text-based interaction with their partner to discuss rankings, explore each other's reasoning, and seek consensus where possible (full agreement was not required). After the interaction, participants re-ranked the items individually. Throughout the task, participants were reminded not to use the internet or any external sources to search for answers. The task page displayed a notification if participants switched to another tab or window. Details on the task setup are provided in Supplementary Section S1, Table S1. 

\begin{figure}[H]
    \centering
    \includegraphics[width=1\textwidth]{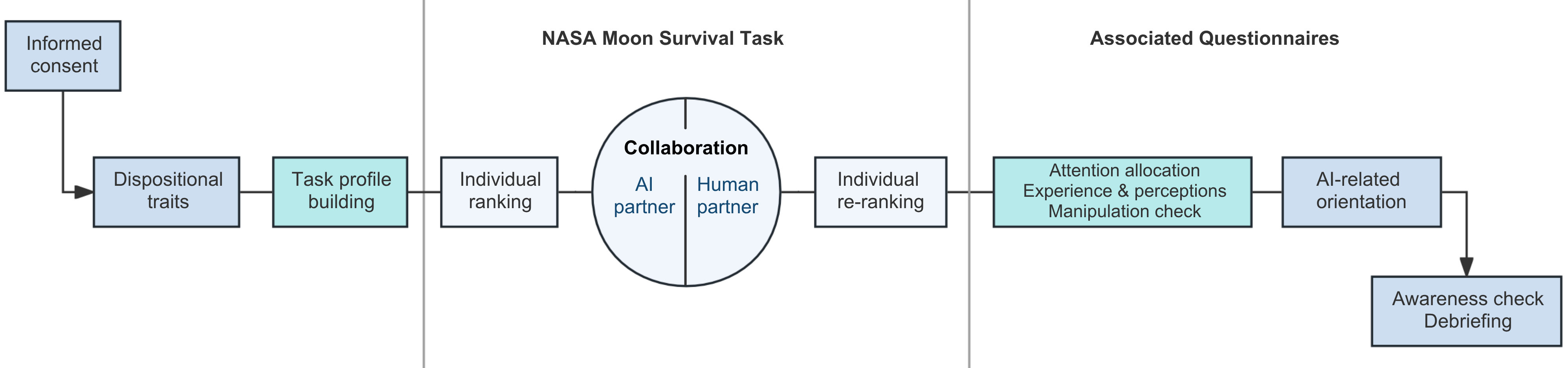}
    \caption{Study procedure}
    \label{fig:study_procedure}
\end{figure}

Following the Moon Survival Task, participants reported their attention allocation during collaboration by recalling how much attention they had devoted to their partner and the interaction, relative to completing the ranking task. Then, participants completed measures of collaboration experience and perceptions of the partner, followed by a manipulation check assessing whether they believed the partner's identity as intended. Additionally, participants responded to measures of dispositional traits and AI-related orientation. Dispositional traits were measured at the beginning of the study to reduce fatigue associated with answering multiple self-report scales after the Moon Survival Task. AI-related orientation was measured at the end to minimise potential demand characteristics. This placement was intended to prevent AI-related constructs from becoming salient prior to the task, particularly given that half of participants were instructed that their partner was human. Participants completed an awareness check before being debriefed and thanked for participation. Figure \ref{fig:study_procedure} depicts the study procedure. 

\subsection{Technical implementation}
The chatbots in both conditions were powered by a customised LLM (\textit{GPT-5-chat-latest}) and operated exclusively in text-based interaction mode. Model customisation was achieved through prompt engineering, using system prompts to tailor the model's behaviour towards human-likeness and task alignment. 

The chatbots were configured to behave like regular participants, exhibiting human-like dialogue acts, reasoning patterns, and imperfections throughout the interaction. Both conditions used matched dialogue structures, task roles, and non-expert knowledge constraints to ensure consistency. The system prompts (Supplementary Section S2) differed only in identity disclosure (AI vs. human) and in specific instructions required to maintain the assigned identity, including responses to identity-related messages. For example, both conditions included the instruction, ``Never use/mention NASA's official rankings, technical data or scientific expertise; never claim expertise.'' In the AI condition, this was preceded by an additional identity-consistent explanation: ``After the crash, you only retain the ability to communicate with your partner and cannot access any external knowledge or survival expertise.'' This setup aimed to examine the effects of partner identity on participants' collaboration and communication. 

Pilot testing with 23 Master's students in an engineering programme was conducted to refine the chatbots' chat style to achieve the desired level of human-likeness and to ensure that the interaction experience felt natural and smooth. Message-display timing was adjusted so that shorter messages were displayed more slowly per word while longer ones were displayed more quickly, with timing randomly varied within predefined ranges.

\begin{figure}[H]
	\centering
	\includegraphics[width=0.9\textwidth]{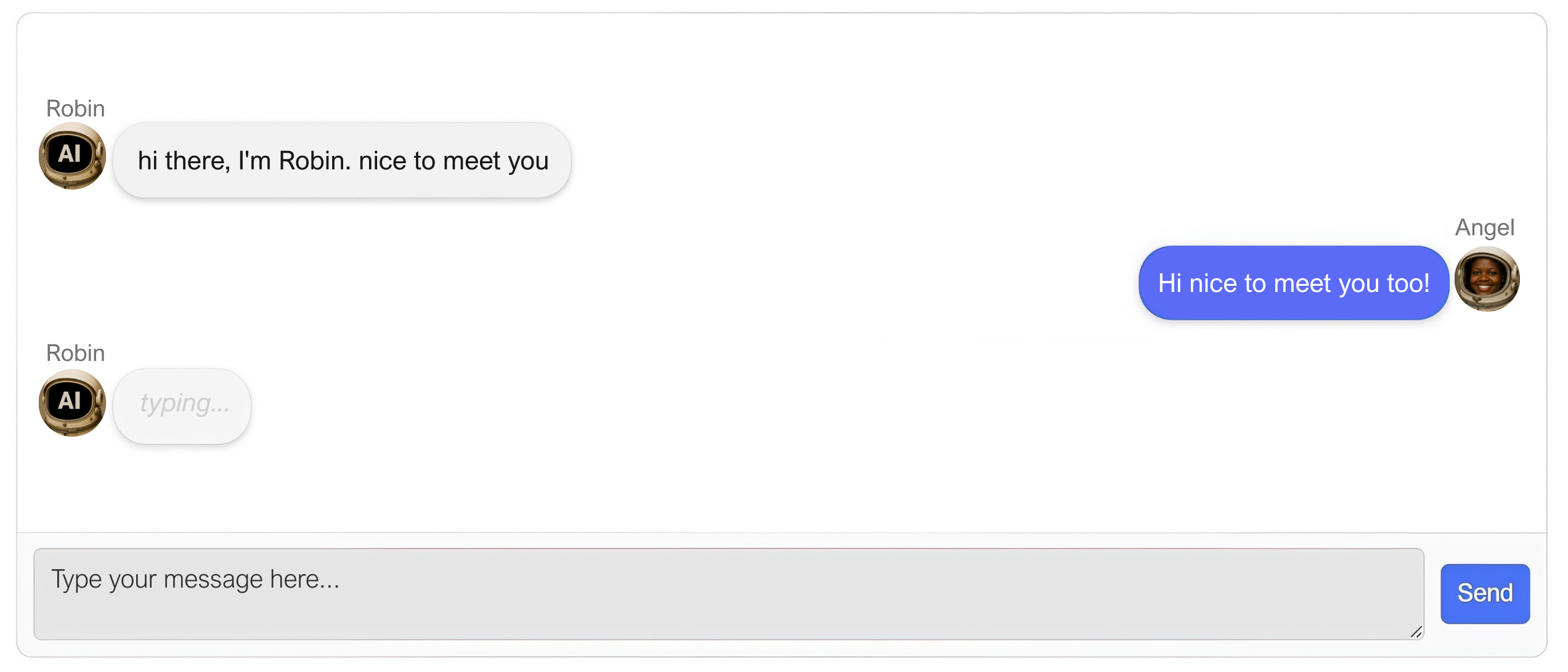}
	\caption{Chat interface in the AI condition}
	\label{fig:interface}
\end{figure}

The chatbot frontend (Figure \ref{fig:interface}) was designed within the Qualtrics platform. The chat interface included message displays, avatars, and pseudonyms to support real-time collaboration while protecting participants' privacy and enhancing task authenticity and engagement. Before beginning the Moon Survival Task, participants were asked to create a nickname and select an avatar from a set of computer-generated portraits to use during the interaction.

\begin{figure}[H]
	\centering
	\includegraphics[width=0.9\textwidth]{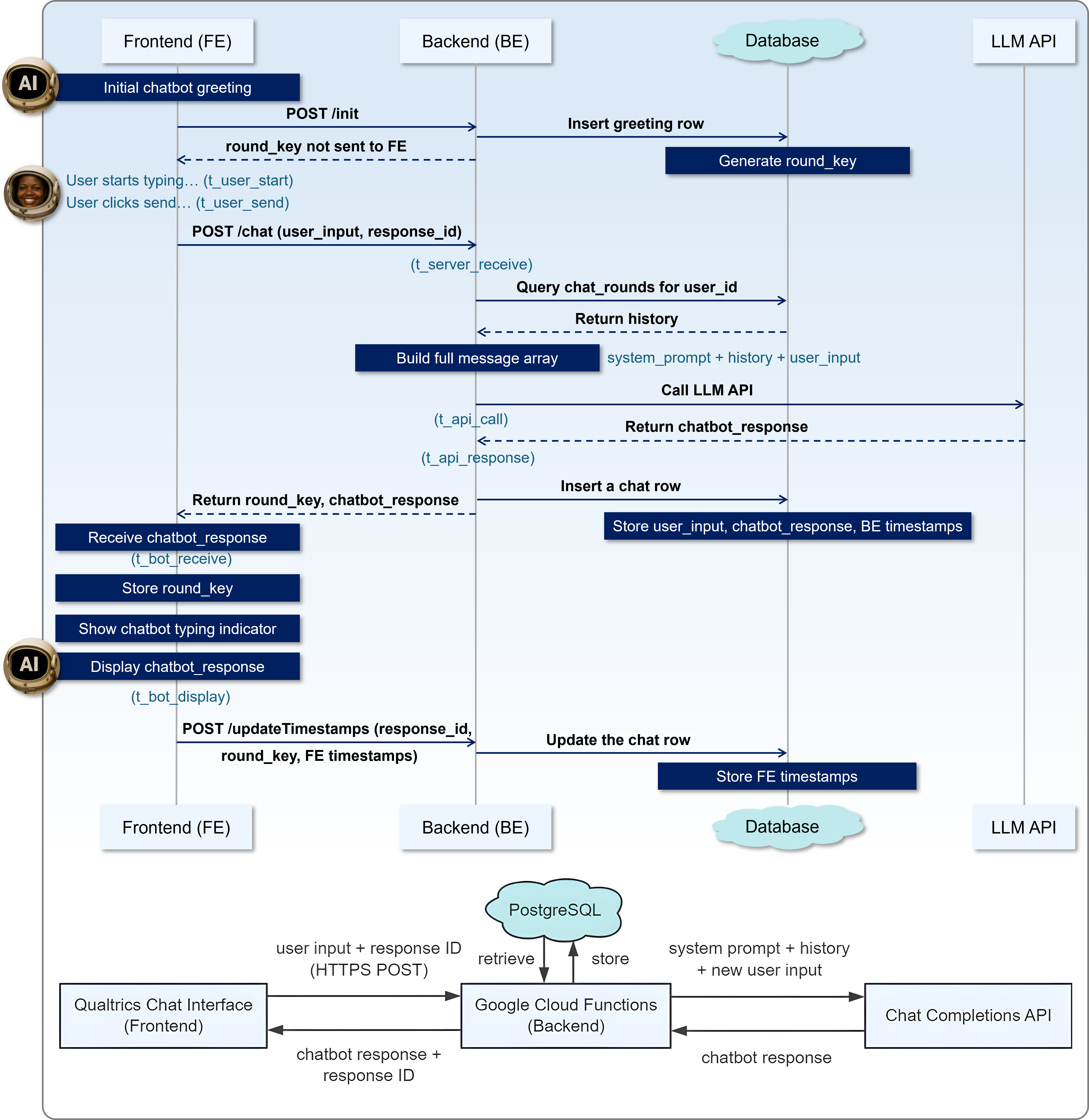}
	\caption{Chatbot architecture and interaction flow}
	\label{fig:chatbot_architecture}
\end{figure}

The chatbot backend (Figure \ref{fig:chatbot_architecture}) was implemented on Google Cloud. Incoming user messages with response IDs were sent via HTTPS POST requests from the Qualtrics frontend to the Google Cloud Run backend. For each call, Cloud Run fetched the prior chat history from Cloud PostgreSQL, prepended the system prompt, appended the new user input in memory, and sent the assembled request to \textit{GPT-5-chat-latest} via the OpenAI Chat Completions API. The API request used a temperature of 0.7 and a maximum of 80 completion tokens. The temperature setting introduced moderate response variability to reflect the natural variation of human conversation. The token limit encouraged relatively concise responses while allowing sufficient space for the chatbot to provide complete responses without being prematurely truncated.

The model response was returned to Cloud Run, which then sent it as a JSON object via HTTPS to the Qualtrics frontend for display. Cloud Run also wrote the new round, including the user input and model response, back to Cloud PostgreSQL to update the chat history for subsequent calls. Additionally, the metadata (i.e., timestamps and response IDs) were logged into Cloud PostgreSQL. Automated stress testing was conducted to ensure that the frontend and backend could handle multiple participants chatting concurrently.

\subsection{Measures}
\subsubsection{Collaboration process}
Participants' contributions to the collaboration process were measured using two complementary sets of indicators (Table \ref{tab:collaboration_process}). The first set comprised manually coded collaborative behaviours, based on a coding scheme adapted from an existing framework for collaborative behaviour in chat-based tasks \parencite{hao_automated_2025, cristea_uncovering_2025, cui_automated_2026}. The adapted scheme included 17 codes across five categories, plus a residual \textit{other} code. The five categories were \textit{maintain communication}, \textit{stay on task}, \textit{elicit information}, \textit{share information}, and \textit{acknowledge}. 

{\small
	\renewcommand{\arraystretch}{1.18}
	\setlength{\tabcolsep}{0pt}
	\setlength{\LTleft}{\fill}
	\setlength{\LTright}{\fill}
	
	\begin{longtable}{@{}L{0.24\textwidth}@{}L{0.73\textwidth}@{}}
		
		\caption{Indicators of the collaboration process}
		\label{tab:collaboration_process} \\
		
		\hline
		\rowcolor[HTML]{E8F1FA}
		{\setlength{\leftskip}{0.35cm}%
			\textbf{Indicators}\par} &
		\textbf{Operationalisation} \\
		\hline
		\endfirsthead
		
		\multicolumn{2}{c}{\tablename~\thetable\ continued from previous page} \\
		\hline
		\rowcolor[HTML]{E8F1FA}
		{\setlength{\leftskip}{0.35cm}%
			\textbf{Indicators}\par} &
		\textbf{Operationalisation} \\
		\hline
		\endhead
		
		\hline
		\multicolumn{2}{r}{\textit{Continued on next page}} \\
		\endfoot
		
		\hline
		\endlastfoot
		
		\multicolumn{2}{L{0.97\textwidth}}{%
			{\setlength{\leftskip}{0.35cm}%
				\textbf{Manually coded collaborative behaviours}\par}%
		} \\*
		
		{\setlength{\leftskip}{0.35cm}%
			Maintain\linebreak communication\par}
		& Proportion of the participant's message turns that serve social or relational functions, including small talk, emotional expression, compliments or encouragement, and discourse concerning the partner's identity. \\
		
		{\setlength{\leftskip}{0.35cm}%
			Stay on task\par}
		& Proportion of the participant's message turns that manage the flow of the task collaboration by regulating discussion, assessing what remains, tracking time, or proposing next stages. \\
		
		{\setlength{\leftskip}{0.35cm}%
			Elicit information\par}
		& Proportion of the participant's message turns that solicit task-relevant input from the partner, including requests for general task information or item clarification, item-related judgements or reasoning, and ranking strategies. \\
		
		{\setlength{\leftskip}{0.35cm}%
			Share information\par}
		& Proportion of the participant's message turns that share task-relevant content with the partner, including general task information or item clarification, item-related judgements or reasoning, and ranking strategies. \\
		
		{\setlength{\leftskip}{0.35cm}%
			Acknowledge\par}
		& Proportion of the participant's message turns that respond to the partner's task-relevant input, including neutral acknowledgement, agreement, accommodation, disagreement, and trade-offs on item placement. \\
		
		\multicolumn{2}{L{0.97\textwidth}}{%
			{\setlength{\leftskip}{0.35cm}%
				\textbf{Automated communicative indicators}\par}%
		} \\*
		
		{\setlength{\leftskip}{0.35cm}%
			Participation\par}
		& Total number of message turns produced by the participant in the chat log. \\
		
		{\setlength{\leftskip}{0.35cm}%
			Internal cohesion\par}
		& Average semantic similarity between the participant's current message turns and their own preceding message turns in the chat log. \\
		
		{\setlength{\leftskip}{0.35cm}%
			Responsivity\par}
		& Average semantic similarity between the participant's message turns and the preceding message turns of their partner in the chat log. \\
		
		{\setlength{\leftskip}{0.35cm}%
			Semantic impact\par}
		& Average semantic similarity between the participant's message turns and the subsequent message turns of their partner in the chat log. \\
		
		{\setlength{\leftskip}{0.35cm}%
			Newness\par}
		& Average proportion of semantically new content in the participant's message turns relative to all preceding turns in the chat log. \\
		
		{\setlength{\leftskip}{0.35cm}%
			Communication\linebreak density\par}
		& Average amount of semantic content conveyed per word across the participant's message turns in the chat log. \\
		
		{\setlength{\leftskip}{0.35cm}%
			Communication elaboration\par}
		& Average number of words per message turn produced by the participant in the chat log. \\
		
	\end{longtable}
	
	\vspace{-0.2cm}
	\noindent\makebox[\textwidth][c]{%
		\begin{minipage}{0.95\textwidth}
			\footnotesize
			\textit{Note.} The full coding scheme for the manually coded collaborative behaviours, including the operationalisation of individual codes within each category, is reported in Supplementary Section S3, Table S2. Category-level behaviours were computed as the proportion of the participant's message turns that included at least one code from the corresponding category. Two adaptations were made to the GCA-derived indicators. First, the original \textit{participation} indexes the participant's contribution relative to what would be expected under equal participation in a group. In the current study, the group-relative adjustment was not applied because the interaction was dyadic and turn-by-turn, rendering this adjustment less informative. Thus, \textit{participation} was operationalised as the raw number of participant turns. Second, the original \textit{social impact} was relabelled \textit{semantic impact}. The calculation was identical, while the relabelling was intended to better reflect that the measure indexes the semantic relatedness between a participant's turns and the subsequent turns of their partner, rather than social influence in a broader sense. One chat log refers to the complete dialogue between the participant and their partner in a single collaboration session.
		\end{minipage}%
	}
}

The unit of manual annotation was the participant message turn. Because the analyses focused on participants' contributions, partner turns were not annotated. However, all preceding turns within the same chat log, including both the participant's earlier turns and the partner's turns, were retained as dialogue context for interpreting the target participant turn. Each participant turn was assessed for the presence or absence of each code, and one turn could receive multiple codes. Category-level behaviours were derived from the code-level annotations: a category was treated as present for a turn when at least one code within that category was present. The chat logs underwent independent double annotation, and the two annotators reviewed discrepancies through discussion to establish the reference labels. Inter-rater reliability statistics are reported in Supplementary Section S3, Table S3.

The second set consisted of automated communicative indicators during collaboration. It included six indicators derived from the Group Communication Analysis \parencite[GCA;][]{dowell_group_2019}---\textit{participation}, \textit{internal cohesion}, \textit{responsivity}, \textit{semantic impact}, \textit{newness}, and \textit{communication density}---and one additional metric, \textit{communication elaboration}. Although GCA was originally developed for group collaboration, its logic of modelling semantic cohesion across sequential turns is also applicable to dyadic interaction: each participant turn can be characterised by its semantic relationship to earlier and later turns in the dialogue \parencite{dowell_exploring_2020, dowell_group_2019}. \textit{Communication elaboration} was included to capture the extent to which participants elaborated their message turns during collaboration, complementing the GCA-derived \textit{participation}, which indexes communicative engagement based on the number of participant turns.

\subsubsection{Task performance and collaboration outcome}
Participants' task performance was measured using the normalised Kendall tau distance between their ranking and the expert ranking \parencite{cicirello_kendall_2020,torre_effect_2019}. This measure was computed separately for the pre-collaboration and post-collaboration rankings. 
\[
D_K(R_t,R_{\mathrm{exp}})=
\frac{1}{\binom{n}{2}}
\sum_{1 \leq u < v \leq n}
\mathbf{1}\left[(r_t(u)-r_t(v))(r_{\mathrm{exp}}(u)-r_{\mathrm{exp}}(v)) < 0\right]
\]

Here, \(R_t\) refers to the participant ranking at time point \(t\), either pre-collaboration or post-collaboration, and \(R_{\mathrm{exp}}\) refers to the expert ranking. \(r_t(u)\) and \(r_t(v)\) are the ranking positions of items \(u\) and \(v\) in the participant ranking, and \(r_{\mathrm{exp}}(u)\) and \(r_{\mathrm{exp}}(v)\) are their ranking positions in the expert ranking. In this study, \(n = 15\). \(D_K\) is the normalised Kendall tau distance (i.e., the fraction of discordant item pairs). It ranges from \(0\) to \(1\), with lower values indicating closer alignment with the expert ranking and therefore better task performance.

Collaboration outcome was measured as pre--post improvement towards the expert ranking. This was computed using a difference-over-sum (DOS) metric based on the participant's pre- and post-collaboration ranking distances from the expert ranking.
\[
\mathrm{DOS}_{\mathrm{exp}} =
\frac{
	D_K(R_{\mathrm{pre}},R_{\mathrm{exp}}) - D_K(R_{\mathrm{post}},R_{\mathrm{exp}})
}{
	D_K(R_{\mathrm{pre}},R_{\mathrm{exp}}) + D_K(R_{\mathrm{post}},R_{\mathrm{exp}})
}
\]

Here, \(R_{\mathrm{pre}}\) is the participant pre-collaboration ranking and \(R_{\mathrm{post}}\) is the participant post-collaboration ranking. \(\mathrm{DOS}_{\mathrm{exp}}\) ranges from -1 to 1, with positive values indicating movement closer to the expert ranking after collaboration and negative values indicating movement away. When both \(D_K(R_{\mathrm{pre}},R_{\mathrm{exp}})\) and \(D_K(R_{\mathrm{post}},R_{\mathrm{exp}})\) were 0, \(\mathrm{DOS}_{\mathrm{exp}}\) was treated as missing, as the participant was perfectly aligned with the expert at both time points, making improvement undefined.

\subsubsection{Self-reported attention allocation}
Immediately after the Moon Survival Task, participants self-reported their attention allocation during collaboration using two items. Participants were asked to recall the chat with their partner and estimate how much attention they gave to ``thinking about what my partner might be like'' and ``focusing on how we were communicating'', relative to completing the ranking task. Responses were rated on a 7-point scale (1 = \textit{almost entirely on the task}, 7 = \textit{almost entirely on the partner/interaction}), and the score was the mean rating ($\omega$ = 0.81).

\subsubsection{Subjective collaboration experience}
Participants' subjective collaboration experience was measured using a 6-item scale adapted from \textcite{kim_effect_2018}. A similar adaptation was used by \textcite{ma_eyedraw_2025}. An example item is, ``My partner and I shared the same focus on the task.'' Responses were rated on a 7-point scale (1 = \textit{strongly disagree}, 7 = \textit{strongly agree}), and the score was the mean rating ($\omega$ = 0.73).

\subsubsection{Perceptions of the partner}
Participants' perceived warmth of the partner was assessed as the mean of two items \parencite{mckee_humans_2023}. Participants rated how ``warm'' and ``well-intentioned'' they thought their partner was on a 7-point scale (1 = \textit{not at all}, 7 = \textit{extremely}; $\omega$ = 0.81).

Trust in the partner was measured using a shortened version of the Multi-Dimensional Measure of Trust scale \parencite[MDMT;][]{malle_mdmt_2024, malle_multidimensional_2021}. This scale included five dimensions---reliability, competence, ethicality, transparency, and benevolence---each measured by two items on a 7-point scale (1 = \textit{not at all}, 7 = \textit{extremely}). Items were averaged to create an overall trust score ($\omega$ = 0.91).

Perceived closeness with the partner was measured using a continuous version of the Inclusion of Other in the Self scale \parencite[IOS;][]{aron_inclusion_1992, beranek_continuous_2024}. Participants adjusted the position of two circles labelled ``You'' and ``Other'' so that the degree of overlap represented their perceived closeness with the partner. Greater overlap indicated greater perceived closeness (0 = \textit{no overlap}, 1 = \textit{complete overlap}).

\subsubsection{Manipulation check}
Drawing on \textcite{liu_chatbots_2024}, participants were asked to indicate the identity of the partner they had chatted with, choosing between ``an AI system'' and ``another human participant''. The item noted that it was not an attention-check question and was presented immediately after the measures of collaboration experience and perceptions of the partner.

\subsubsection{AI-related orientation}
Participants' attitudes towards AI were measured using a shortened version of the General Attitudes towards Artificial Intelligence Scale \parencite[GAAIS;][]{bergdahl_self-determination_2023, schepman_initial_2020}. This scale included two subscales for positive attitudes (e.g., ``Much of society will benefit from a future full of Artificial Intelligence'') and negative attitudes (e.g., ``I think Artificial Intelligence is dangerous''). Responses were rated on a 7-point scale (1 = \textit{strongly disagree}, 7 = \textit{strongly agree}). The score for each subscale was the mean rating of the corresponding items ($\omega$ = 0.88 and 0.87, respectively). 

AI knowledge was self-reported and assessed as the mean of two items \parencite{mckee_humans_2023}. Participants rated how knowledgeable they were about AI and LLMs on a 7-point scale (1 = \textit{not at all}, 7 = \textit{extremely}; $\omega$ = 0.79).

Participants were also asked to recall their use of LLMs in the past month, either through relevant products or directly via API, and rate their usage frequency (0 = \textit{never}, 7 = \textit{many times a day}). Participants with a frequency score of at least 1 (\textit{once a month}) further rated their usage satisfaction on a 7-point scale (1 = \textit{not at all}, 7 = \textit{extremely}; \citeauthor{lopatovska_talk_2019}, \citeyear{lopatovska_talk_2019}).

Notably, the instructions made clear to participants that these measures assessed their general AI-related orientation, without reference to the specific partner or interaction in the Moon Survival Task.

\subsubsection{Dispositional traits}
Participants' personality was measured using the Big Five Inventory-10 \parencite[BFI-10;][]{rammstedt_measuring_2007} on five dimensions: extraversion, agreeableness, conscientiousness, neuroticism, and openness. Each dimension was assessed as the mean of two items on a 5-point scale (1 = \textit{strongly disagree}, 5 = \textit{strongly agree}), and their $\omega$ coefficients were 0.51, 0.50, 0.74, 0.80, and 0.46, respectively. 

Collaborative disposition was measured using items from the Programme for International Student Assessment (PISA) 2015 background questionnaire \parencite{oecd_pisa_2017, kuger_dispositions_2016}. An example item is, ``I prefer working as part of a team to working alone.'' Responses were rated on a 4-point scale (1 = \textit{strongly disagree}, 4 = \textit{strongly agree}), and the score was the mean rating ($\omega$ = 0.86).

\subsection{Participants}
Participants were recruited from Prolific and were eligible if they were aged 18 or older, reported English as their primary language, and had completed at least a high-school diploma or equivalent. The education criterion was intended to support task comprehension and meaningful engagement with the collaborative decision-making process. Participants were also required to have at least 20 completed submissions on Prolific with an approval rate of at least 98\%, and to have confirmed on Prolific that they were willing to take part in studies involving temporary deception followed by debriefing. Participants with prior experience of the Moon Survival Task were screened out.

A total of 299 participants were recruited. Ten participants were removed from the initial sample because their chat logs showed: (1) apparent use of an external LLM or other tool (\textit{n} = 1), (2) insufficient task coverage, with fewer than seven of the 15 items discussed (\textit{n} = 3), or (3) minimal engagement, with the participant's responses consisting almost entirely of minimal acknowledgements, such as ``ok'' or ``yeah'', apart from item names (\textit{n} = 5); and one for duplicate participation: the participant entered the study twice at similar time points, once in the AI condition and once in the human condition (\textit{n} = 1). This left a sample of 289 participants after these data-quality exclusions. For the primary analyses, one participant in the AI condition was further excluded because they identified their partner as human in the manipulation check, and 47 participants in the human condition were excluded because they identified their partner as AI. 

The primary analytic sample comprised \textit{N} = 241 participants, with 141 in the AI condition and 100 in the human condition. This exceeded the minimum required sample size of 200 indicated by a priori power analysis \parencite{brysbaert_how_2019}, assuming \textit{d} = 0.40, $\alpha$ = 0.05, and 80\% power for both 2 $\times$ 2 mixed designs for task performance and one-way between-subjects designs for the other dependent variables. Of the 241 participants, 128 were female, 112 were male, and 1 did not report their sex. Participants were aged 19 to 75 years (\textit{M} = 37.03, \textit{SD} = 11.98). Nearly half identified as White (49.38\%), followed by Black (34.02\%), Asian (9.13\%), Mixed (5.81\%), and Other (1.66\%). Participants resided in 22 countries, mostly in Western Europe (46.47\%), Africa (30.29\%), and North America (19.92\%); the remainder were in South and Southeast Asia (1.66\%), Central/Eastern Europe (0.83\%), Oceania (0.41\%), and South America (0.41\%). Overall, 66.80\% resided in WEIRD countries (Western, Educated, Industrialised, Rich, and Democratic; \citeauthor{henrich_weirdest_2010}, \citeyear{henrich_weirdest_2010}) and 33.20\% in non-WEIRD countries.

\subsection{Data analysis}
Missing data and outlier treatment were conducted in SPSS v31.0. Inferential analyses were run in R v4.5.1. There was missing data for sex (0.41\%), collaboration outcome (0.41\%), and LLM usage satisfaction (9.54\%). The relatively high missing data rate for LLM usage satisfaction resulted from participants who had not used LLMs in the past month (usage frequency = 0) not being asked to report satisfaction. However, the satisfaction item asked about general satisfaction with LLM use rather than satisfaction specifically in the past month; thus, the construct could still be applicable to these participants despite the survey routing, and the expectation--maximisation algorithm was used for data imputation. Winsorisation was used to handle outliers (0.41\%--2.07\%) that exceeded the $\pm$ 3 standard deviation (\textit{SD}) threshold in the analytic sample \parencite{andre_outlier_2022}. Descriptives included means and \textit{SD}s, or frequencies where appropriate. For scale reliability, $\omega$ coefficients were calculated based on confirmatory factor analysis \parencite{flora_your_2020}. To address uncertainty in a priori covariate selection, the least absolute shrinkage and selection operator (LASSO) regression was employed to identify user-characteristic covariates \parencite{mcneish_using_2015}. The identified covariates were adjusted for in the later analyses.

\subsubsection{Primary analyses}
For \textbf{RQ1}, a multivariate general linear model (GLM) examined the effect of partner identity (AI vs. human) on the collaboration process. The two sets of process indicators were analysed separately. When a significant multivariate effect was found, follow-up univariate GLMs were conducted for each indicator, with \textit{p}-values corrected within each set using the Benjamini--Hochberg (BH) procedure to control the false discovery rate across multiple comparisons.

For \textbf{RQ2}, a linear mixed model (LMM) examined the effects of partner identity (AI vs. human) and ranking time (pre- vs. post-collaboration) on task performance, following \textcite{spieler_introduction_2019}. While collaboration outcome was operationalised as pre--post ranking improvement, the primary analysis used pre- and post-collaboration task performance directly, allowing change following collaboration to be modelled while accounting for the non-independence of observations within participants. The model included a random intercept for participants, and partner identity, ranking time, and their interaction as fixed effects.

For \textbf{RQ3}, a GLM examined the effect of partner identity (AI vs. human) on subjective collaboration experience. For \textbf{RQ4}, a multivariate GLM examined the effect of partner identity (AI vs. human) on perceptions of the partner. When a significant multivariate effect was found, follow-up univariate GLMs were conducted for each perception variable, using BH-corrected \textit{p}-values.

For \textbf{RQ5}, exploratory analyses examined the potential moderating effects of attention allocation and user characteristics. Specifically, a series of GLMs, or multivariate GLMs where appropriate, tested whether these variables moderated the effect of partner identity (AI vs. human) on the collaboration process, subjective collaboration experience, and perceptions of the partner. A series of LMMs tested whether these variables moderated the effects of partner identity (AI vs. human) and ranking time (pre- vs. post-collaboration) on task performance. For each category of dependent variables, each moderator was tested separately, with the resulting \textit{p}-values BH-corrected within each moderator family: attention allocation; AI-related orientation (positive and negative attitudes towards AI, AI knowledge, LLM usage frequency and satisfaction); dispositional traits (Big Five personality traits and collaborative disposition); and demographics (age, sex, ethnicity, and country of residence).

For models involving interaction terms, significant interactions were followed up using the Johnson--Neyman technique for continuous moderators and simple effects analyses for categorical moderators. Prior to the analyses, deviation coding was applied to categorical variables. Partial eta-squared ($\eta_p^2$) and Hedges' \textit{g} with 95\% confidence interval (CI) were calculated as effect size estimates where appropriate. Model assumptions and multicollinearity were checked. Because homoscedasticity assumptions were not met for some models, heteroscedasticity-robust HC3 standard errors were applied in all univariate GLMs \parencite{long_using_2000}. For LMMs, heterogeneous residual variance across partner identity $\times$ ranking time cells was modelled \parencite{pinheiro_nlme_2026}.

\subsubsection{Descriptive comparison with meta-analytic evidence}
The current study's results were descriptively compared with a prior meta-analysis \parencite{zhou_systematic_2026}, which benchmarked human responses in human--agent vs. human--human interactions prior to GenAI. That meta-analysis quantified the effects of partner type (agent vs. human) on a range of individuals' psychological and behavioural responses; partner type was conceptualised more broadly than partner identity in the current study, as that work included both comparisons between different types of interaction partners and comparisons focusing on partner identity. Accordingly, Bayesian models corresponding to the primary frequentist analyses were fitted for dependent variables that had conceptual counterparts in the meta-analysis: task performance, subjective collaboration experience, and perceptions of the partner. Bayesian analyses were not planned for the collaboration process, as these indicators had no meta-analytic counterparts.

Weakly informative priors were used. For GLMs, the effects of partner identity were assigned a Cauchy(0, $1/\sqrt{2}$) prior \parencite{rouder_bayesian_2009,gronau_bayesian_2017}, equivalent to Cauchy(0, $1/(2\sqrt{2})$) on the coefficient scale under deviation coding. For the LMM of task performance, the same prior was applied to the main effects of partner identity and ranking time, while their interaction was assigned Cauchy(0, $1/(4\sqrt{2})$). Across models, intercepts and covariate effects, where present, were assigned Student-\textit{t}(3, 0, 1) priors. Where heterogeneous residual variance was modelled, residual-scale coefficients were assigned Student-\textit{t}(3, 0, 0.5) priors.

The strength of evidence was quantified using Bayes factors ($\mathrm{BF}_{10}$), comparing the alternative hypothesis ($\mathrm{H}_{1}$) against the null hypothesis ($\mathrm{H}_{0}$). $\mathrm{BF}_{10}$ values were interpreted alongside the corresponding meta-analytic effects. $\mathrm{BF}_{10}$ < 1 indicates the data are more supportive of $\mathrm{H}_{0}$ than $\mathrm{H}_{1}$, with values of 1/3--1 indicating ambiguous evidence, 1/10--1/3 substantial evidence, 1/30--1/10 strong evidence, 1/100--1/30 very strong evidence, and < 1/100 decisive evidence in support of $\mathrm{H}_{0}$; $\mathrm{BF}_{10}$ = 1 indicates perfect ambiguity; $\mathrm{BF}_{10}$ > 1 indicates the data are more supportive of $\mathrm{H}_{1}$, with values of 1--3, 3--10, 10--30, 30--100, and > 100 indicating ambiguous, substantial, strong, very strong, and decisive evidence in support of $\mathrm{H}_{1}$, respectively \parencite{wetzels_default_2012,liu_systematic_2024}. 

For task performance, the frequentist LMM allowed heterogeneous residual variances across partner identity $\times$ ranking time cells. The same heteroscedastic specification was initially adopted for the Bayesian LMM; however, this model showed sampling diagnostic issues, notably low Bayesian fraction of missing information (BFMI), potentially reflecting the more challenging posterior geometry introduced by the heteroscedastic residual structure. As these issues risk compromising marginal likelihood estimation for $\mathrm{BF}_{10}$ computation \parencite{gronau_tutorial_2017}, the Bayesian LMM was re-specified with homogeneous residual variance while retaining the same fixed-effect structure and a random intercept for participants.

For perceptions of the partner, Bayesian evidence was evaluated using univariate Bayesian GLMs for each perception variable, not a multivariate model yielding an omnibus $\mathrm{BF}_{10}$. A multivariate approach would compare a joint model estimating the full vector of partner identity effects against a model constraining the entire vector to zero \parencite{mulder_bayesian_2022}. When effects vary across dependent variables, such a comparison can be difficult to interpret, as evidence for stronger effects on some variables may be attenuated by the complexity penalty incurred for estimating effects across the full variable set \parencite{kass_bayes_1995, schad_workflow_2023}. Additionally, as the meta-analysis was organised by individual variable counterparts rather than by a multivariate composite, the univariate approach enabled direct comparison with the meta-analytic evidence.

\subsubsection{Supplementary analyses}
To assess the robustness of the main effects of partner identity to covariate adjustment, the frequentist analyses were repeated without LASSO-identified covariates where such covariates had been included in the primary models. To assess the robustness of the Bayesian results to prior specification, the Bayesian analyses were repeated using a Student-\textit{t}(3, 0, 1) prior for the effects of partner identity. This alternative prior places less density at zero and more on moderate-to-large effects, and has lighter tails than Cauchy(0, $1/\sqrt{2}$). Priors for intercepts, covariate effects where present, and residual-scale coefficients were kept the same as in the main Bayesian analyses. Moreover, to assess robustness to missing-data imputation, analyses involving LLM usage satisfaction were repeated using complete cases.

Regarding manually coded collaborative behaviours, primary analyses focused on the category level. In addition, four conceptually motivated metrics were derived from specific codes: information share--elicit balance, length-adjusted reasoning share, positive alignment, and critical engagement. Detailed justifications and computational formulae are provided in Supplementary Section S12. Compared with category-level behaviours, these metrics provided a more targeted and conceptually meaningful lens for examining task-relevant collaborative behaviours. Supplementary analyses focused on the four derived metrics, instead of all 18 codes, to reduce the multiple-comparison burden, avoid overemphasising low-frequency codes, and improve interpretability. Code-level indicators were reported for descriptive purposes.

To better understand the asymmetric manipulation-check failure rates (AI condition: 1/142; human condition: 47/147), supplementary analyses were conducted within the human condition, comparing participants who passed vs. failed the manipulation check. Given the potential selection bias arising from these unequal exclusions, two-group analysis across all participants (\textit{N} = 289) by assigned condition was also conducted. This analysis, however, estimated a different effect from that targeted by the primary analyses. The current study examined how responses differed according to psychologically represented partner identity. The manipulation check was used to establish whether participants believed their partner to be AI or human as intended. Analysing participants by assigned condition instead estimated the effect of identity framing irrespective of whether that framing was psychologically accepted.

\section{Results}
Descriptive statistics for all variables, both within and collapsed across conditions, are reported in Supplementary Section S4, Table S4. Bivariate correlations among the key collaboration-related variables are reported in Supplementary Section S5, Tables S5--S7. Before the primary analyses, LASSO regressions were conducted to identify the influential user-characteristic covariates for four types of dependent variables: collaboration process, task performance, subjective collaboration experience, and perceptions of the partner. LASSO identified specific covariates for subjective collaboration experience and perceptions of the partner, but not for the other variables; detailed results are reported in Supplementary Section S6, Table S8. The identified covariates were included in the corresponding analyses.

\subsection{RQ1: Does partner identity have an impact on the collaboration process?}
A multivariate GLM examined the effect of partner identity (AI vs. human) on manually coded category-level collaborative behaviours: \textit{maintain communication}, \textit{stay on task}, \textit{elicit information}, \textit{share information}, and \textit{acknowledge}. Results showed that the multivariate effect of partner identity was significant, Pillai's trace = 0.114, \textit{F}(5, 235) = 6.04, \textit{p} < 0.001.

Follow-up univariate GLMs were conducted for each category-level behaviour, with BH correction applied to the resulting \textit{p} values. The effect of partner identity was significant for \textit{maintain communication}, \textit{F}(1, 239) = 25.97, \textit{p} < 0.001, $p_{BH}$ < 0.001, $\eta^2_p$ = 0.098. The effect of partner identity was not significant for \textit{stay on task}, \textit{F}(1, 239) = 1.16, \textit{p} = 0.283, $p_{BH}$ = 0.444; \textit{elicit information}, \textit{F}(1, 239) = 0.86, \textit{p} = 0.355, $p_{BH}$ = 0.444; \textit{share information}, \textit{F}(1, 239) = 1.44, \textit{p} = 0.231, $p_{BH}$ = 0.444; or \textit{acknowledge}, \textit{F}(1, 239) = 0.02, \textit{p} = 0.888, $p_{BH}$ = 0.888. Accordingly, participants in the AI condition engaged in communication-maintenance behaviours less frequently than those in the human condition, Hedges' \textit{g} = -0.660 [-0.92, -0.41]. However, there were no significant differences in the other four category-level collaborative behaviours. A sensitivity analysis excluding identity-related discussion from \textit{maintain communication} showed that the effect of partner identity remained significant, \textit{F}(1, 239) = 27.37, \textit{p} < 0.001, $p_{BH}$ < 0.001, $\eta^2_p$ = 0.103, Hedges' \textit{g} = -0.676 [-0.93, -0.42].

A separate multivariate GLM examined the effect of partner identity (AI vs. human) on automated communicative indicators: \textit{participation}, \textit{internal cohesion}, \textit{responsivity}, \textit{semantic impact}, \textit{newness}, \textit{communication density}, and \textit{communication elaboration}. Results showed that the multivariate effect of partner identity was significant, Pillai's trace = 0.071, \textit{F}(7, 233) = 2.56, \textit{p} = 0.015.

Follow-up univariate GLMs were conducted for each indicator. Before BH correction, the effect of partner identity was not significant for \textit{participation}, \textit{F}(1, 239) = 2.15, \textit{p} = 0.144; \textit{internal cohesion}, \textit{F}(1, 239) = 0.43, \textit{p} = 0.513; or \textit{responsivity}, \textit{F}(1, 239) = 0.44, \textit{p} = 0.510. The effect of partner identity was significant for \textit{semantic impact}, \textit{F}(1, 239) = 6.80, \textit{p} = 0.010, $\eta^2_p$ = 0.028; \textit{newness}, \textit{F}(1, 239) = 4.00, \textit{p} = 0.047, $\eta^2_p$ = 0.016; \textit{communication density}, \textit{F}(1, 239) = 4.61, \textit{p} = 0.033, $\eta^2_p$ = 0.0189; and \textit{communication elaboration}, \textit{F}(1, 239) = 5.24, \textit{p} = 0.023, $\eta^2_p$ = 0.021. 

Compared with participants in the human condition, participants in the AI condition showed lower \textit{semantic impact}, with their message turns exhibiting lower semantic similarity to subsequent partner turns, Hedges' \textit{g} = -0.341 [-0.60, -0.08], and lower \textit{communication elaboration}, with shorter message turns, Hedges' \textit{g} = -0.304 [-0.56, -0.04]. Additionally, they showed greater \textit{newness}, introducing more new information, Hedges' \textit{g} = 0.252 [0.004, 0.50], and greater \textit{communication density}, producing more semantically dense message turns, Hedges' \textit{g} = 0.271 [0.02, 0.52]. After BH correction, however, none of the univariate effects remained statistically significant, $p_{BH}$s $\geq$ 0.070. This reveals that partner identity had a significant omnibus effect on automated communicative indicators, but the specific indicator-level differences should be treated as exploratory.

\subsection{RQ2: Does partner identity have an impact on changes in task performance from before to after collaboration?}
An LMM was conducted with a random intercept for participants, and partner identity (AI vs. human), ranking time (pre- vs. post-collaboration), and their interaction as fixed effects. Results showed that the interaction between partner identity and ranking time was not significant, \textit{F}(1, 239) = 0.07, \textit{p} = 0.791, indicating that pre--post changes in task performance did not differ between the AI and human conditions. The main effect of partner identity was also not significant, \textit{F}(1, 239) = 0.08, \textit{p} = 0.783. The main effect of ranking time was significant, \textit{F}(1, 239) = 207.77, \textit{p} < 0.001, $\eta^2_p$ = 0.465. Averaged across conditions, participants showed lower ranking distance from the expert ranking after collaboration than before, indicating greater task performance, Hedges' \textit{g} = 0.830 [0.72, 0.94].

The Bayesian analysis was consistent with the frequentist results, with substantial evidence for the absence of the interaction between partner identity and ranking time on task performance, $\mathrm{BF}_{10}$ = 0.116 (full results in Supplementary Section S7, Table S9). As participants' task performance was measured before and after collaboration, this interaction directly tested whether the two conditions differed in pre--post performance improvement. This $\mathrm{BF}_{10}$ was thus treated as the current study's evidence concerning the effect of partner identity on objective task performance. This result was consistent with the prior meta-analytic finding of strong evidence for the null partner effect on objective task performance (Table \ref{tab:comparison}).

\subsection{RQ3: Does partner identity have an impact on subjective collaboration experience?}
A GLM examined the effect of partner identity (AI vs. human) on subjective collaboration experience, adjusting for LASSO-identified covariates (i.e., positive attitudes towards AI and collaborative disposition). Results showed that the effect of partner identity was not significant, \textit{F}(1, 237) = 0.22, \textit{p} = 0.636. 

The Bayesian analysis was consistent with the frequentist results, with substantial evidence for the absence of the effect of partner identity on subjective collaboration experience, $\mathrm{BF}_{10}$ = 0.145 (Supplementary Section S7, Table S10). This result was consistent with the prior meta-analytic finding of substantial evidence for the null partner effect on interaction satisfaction (Table \ref{tab:comparison}).

\subsection{RQ4: Does partner identity have an impact on perceptions of the partner?}
A multivariate GLM examined the effect of partner identity (AI vs. human) on perception variables, including perceived warmth of the partner, trust in the partner, and perceived closeness with the partner, adjusting for LASSO-identified covariates (i.e., positive attitudes towards AI, LLM usage satisfaction, agreeableness, conscientiousness, collaborative disposition, and ethnicity). Results showed that the multivariate effect of partner identity was not significant, Pillai's trace = 0.024, \textit{F}(3, 231) = 1.86, \textit{p} = 0.137. Accordingly, follow-up univariate GLMs were not conducted.

Nevertheless, to enable comparison with the meta-analytic evidence, univariate Bayesian GLMs were conducted for each perception variable as planned. Full results are reported in Supplementary Section S7, Tables S11--S13. First, the Bayesian analyses showed ambiguous evidence for the effect of partner identity on perceived warmth, $\mathrm{BF}_{10}$ = 1.567. The prior meta-analysis found that, although there was very strong evidence for an overall partner effect on perceived likeability, this effect was not observed when agent and human partners had matched appearances, with substantial evidence supporting the null effect. Second, the Bayesian analyses showed substantial evidence for the absence of the effect of partner identity on trust, $\mathrm{BF}_{10}$ = 0.293. This was broadly consistent with the prior meta-analytic finding of ambiguous evidence for the null partner effect on subjective trust. Third, the Bayesian analyses showed substantial evidence for the absence of the effect of partner identity on perceived closeness, $\mathrm{BF}_{10}$ = 0.148. This mirrored the meta-analytic finding of substantial evidence for the null partner effect on perceived partner relational qualities.

Furthermore, as perceived competence of the partner was identified as a distinct perception outcome in the meta-analysis, an additional Bayesian GLM was conducted for the perceived competence dimension of the trust measure, enabling a more direct comparison with the meta-analytic evidence. Results showed substantial evidence for the absence of the effect of partner identity on perceived competence, $\mathrm{BF}_{10}$ = 0.126. The prior meta-analysis found decisive evidence for an overall partner effect on perceived competence, while this effect was reduced when agent and human partners had matched appearances, with ambiguous evidence supporting the null effect though. The corresponding comparisons for these perception variables are provided in Table \ref{tab:comparison}.

{\small
	\renewcommand{\arraystretch}{1.18}
	\setlength{\tabcolsep}{0pt}
	\setlength{\LTleft}{\fill}
	\setlength{\LTright}{\fill}
	
	\begin{longtable}{
			@{}C{0.20\textwidth}
			@{}C{0.14\textwidth}
			@{}C{0.14\textwidth}
			@{}C{0.20\textwidth}
			@{}C{0.14\textwidth}
			@{}C{0.14\textwidth}@{}
		}
		
		\caption{Comparison with meta-analytic evidence}
		\label{tab:comparison} \\
		
		\hline
		\rowcolor[HTML]{E8F1FA}
		\textbf{Current-study\linebreak variable} &
		\textbf{Current-study $\mathrm{BF}_{10}$} &
		\textbf{Current-study evidence} &
		\textbf{Meta-analytic counterpart} &
		\textbf{Meta-analytic $\mathrm{BF}_{10}$} &
		\textbf{Meta-analytic evidence} \\
		\hline
		\endfirsthead
		
		\multicolumn{6}{c}{\tablename~\thetable\ continued from previous page} \\
		\hline
		\rowcolor[HTML]{E8F1FA}
		\textbf{Current-study\linebreak variable} &
		\textbf{Current-study $\mathrm{BF}_{10}$} &
		\textbf{Current-study evidence} &
		\textbf{Meta-analytic counterpart} &
		\textbf{Meta-analytic $\mathrm{BF}_{10}$} &
		\textbf{Meta-analytic evidence} \\
		\hline
		\endhead
		
		\hline
		\multicolumn{6}{r}{\textit{Continued on next page}} \\
		\endfoot
		
		\hline
		\endlastfoot
		
		Changes in task performance
		& 0.116
		& Substantial
		& Objective task performance
		& 0.062
		& Strong \\
		
		Subjective collaboration experience
		& 0.145
		& Substantial
		& Interaction\linebreak satisfaction
		& 0.154 
		& Substantial \\
		
		Perceived warmth\linebreak of the partner
		& 1.567
		& Ambiguous
		& Perceived likeability (matched appearance)
		& 0.116 
		& Substantial \\
		
		Trust in\linebreak the partner
		& 0.293
		& Substantial
		& Subjective\linebreak trust
		& 0.358 
		& Ambiguous \\
		
		Perceived closeness\linebreak with the partner
		& 0.148
		& Substantial
		& Perceived partner relational qualities
		& 0.320 
		& Substantial \\
		
		Perceived competence\linebreak of the partner
		& 0.126
		& Substantial
		& Perceived competence (matched appearance)
		& 0.347 
		& Ambiguous \\
		
		Collaboration process\linebreak indicators
		& --
		& --
		& No comparable\linebreak outcomes
		& -- 
		& -- \\
		
	\end{longtable}
	
	\vspace{-0.2cm}
	\noindent\makebox[\textwidth][c]{%
		\begin{minipage}{0.95\textwidth}
			\footnotesize
			\textit{Note.} Bayesian analyses were not conducted for the collaboration-process indicators, as they had no conceptual counterparts in the meta-analysis. For task performance, the meta-analytic $\mathrm{BF}_{10}$ concerned the partner effect on objective task performance. The current-study $\mathrm{BF}_{10}$ concerned the partner identity $\times$ ranking time interaction, testing whether performance improvement from before to after collaboration differed by partner identity. These two analyses were treated as conceptually corresponding despite differences in outcome operationalisation and statistical models. For perceived warmth and competence, meta-analytic evidence from the subgroup in which agent and human partners had matched appearances was used to provide the comparable evidence. Perceived competence was assessed as a dimension of the trust measure in the current study. Evidence strength was classified according to $\mathrm{BF}_{10}$, with values below 1 favouring the null hypothesis ($\mathrm{H}_{0}$) and values above 1 favouring the alternative hypothesis ($\mathrm{H}_{1}$).
		\end{minipage}%
	}
}

\subsection{RQ5: Does the impact of partner identity vary by user characteristics or attention allocation during collaboration?}
Exploratory analyses examined the potential moderating effects of self-reported attention allocation and user characteristics, including AI-related orientation, dispositional traits, and demographics. For automated communicative indicators, task performance and subjective collaboration experience, the data did not provide statistical evidence of moderation by attention allocation or any of the user characteristics. In contrast, statistically significant moderating effects were found for manually coded collaborative behaviours and perceptions of the partner. For concision, only statistically significant results are presented in this section; full results, including non-significant effects, are reported in Supplementary Section S8, Table S15.

\subsubsection{Manually coded collaborative behaviours}
\paragraph{LLM usage frequency as a moderator.}
To decompose the significant multivariate moderating effect of LLM usage frequency, follow-up univariate moderation GLMs were conducted for each category-level behaviour. The interaction between partner identity and usage frequency was significant for \textit{maintain communication}, \textit{F}(1, 237) = 18.18, \textit{p} < 0.001, $p_{BH}$ < 0.001, $\eta^2_p$ = 0.071. The interaction was not significant for \textit{stay on task}, \textit{F}(1, 237) = 0.40, \textit{p} = 0.530, $p_{BH}$= 0.530; \textit{elicit information}, \textit{F}(1, 237) = 1.28, \textit{p} = 0.259, $p_{BH}$ = 0.356; \textit{share information}, \textit{F}(1, 237) = 1.45, \textit{p} = 0.229, $p_{BH}$ = 0.356; or \textit{acknowledge}, \textit{F}(1, 237) = 1.15, \textit{p} = 0.285, $p_{BH}$ = 0.356.

\begin{figure}[H]
	\centering
	\includegraphics[width=0.47\textwidth]{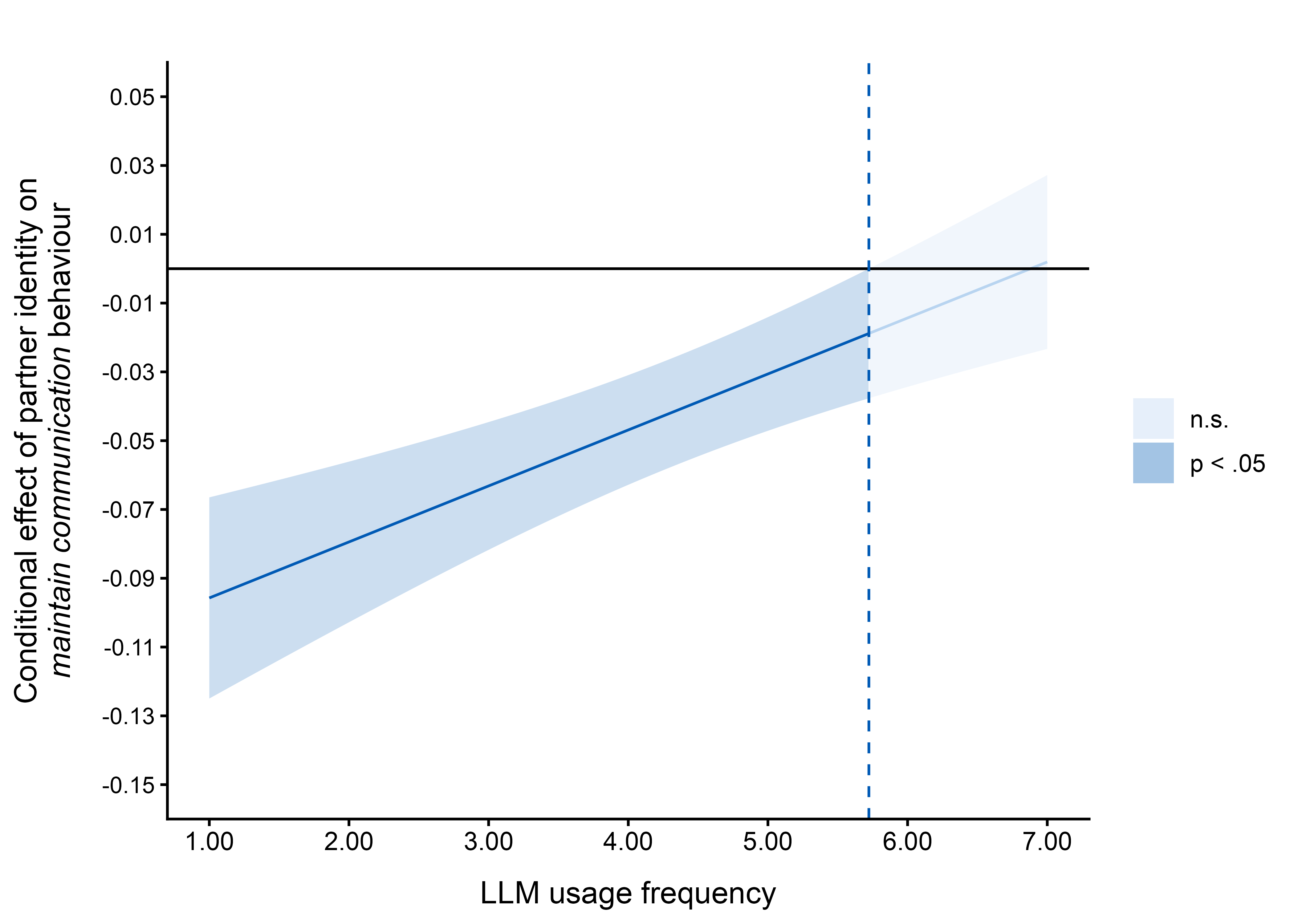}
	\caption{Johnson--Neyman plot depicting the conditional effect of partner identity on \textit{maintain communication} across values of LLM usage frequency, with 95\% CIs. Participant counts below and above the threshold of 5.72 were 138 and 103, respectively.}
	\label{fig:jn_uf_mc}
\end{figure}

Follow-up analysis using the Johnson--Neyman technique was conducted for \textit{maintain communication}. As illustrated in Figure \ref{fig:jn_uf_mc}, participants in the AI condition engaged in communication-maintenance behaviours significantly less frequently than those in the human condition at lower levels of LLM usage frequency (below 5.72), but this effect was not significant at higher levels.

\subsubsection{Perceptions of the partner}
\paragraph{Self-reported attention allocation as a moderator.} 
To decompose the significant multivariate moderating effect of self-reported attention allocation, follow-up univariate moderation GLMs were conducted for each perception variable. The interaction between partner identity and attention allocation was significant for perceived warmth, \textit{F}(1, 231) = 4.76, \textit{p} = 0.030, $p_{BH}$ = 0.039, $\eta^2_p$ = 0.020; trust, \textit{F}(1, 231) = 7.35, \textit{p} = 0.007, $p_{BH}$ = 0.022, $\eta^2_p$ = 0.031; and perceived closeness, \textit{F}(1, 231) = 4.32, \textit{p} = 0.039, $p_{BH}$ = 0.039, $\eta^2_p$ = 0.018. 

\begin{figure}[H]
	\centering
	\makebox[\textwidth][c]{%
		\begin{minipage}{1.15\textwidth}
			\centering
			\begin{subfigure}[t]{0.31\linewidth}
				\centering
				\includegraphics[width=\linewidth]{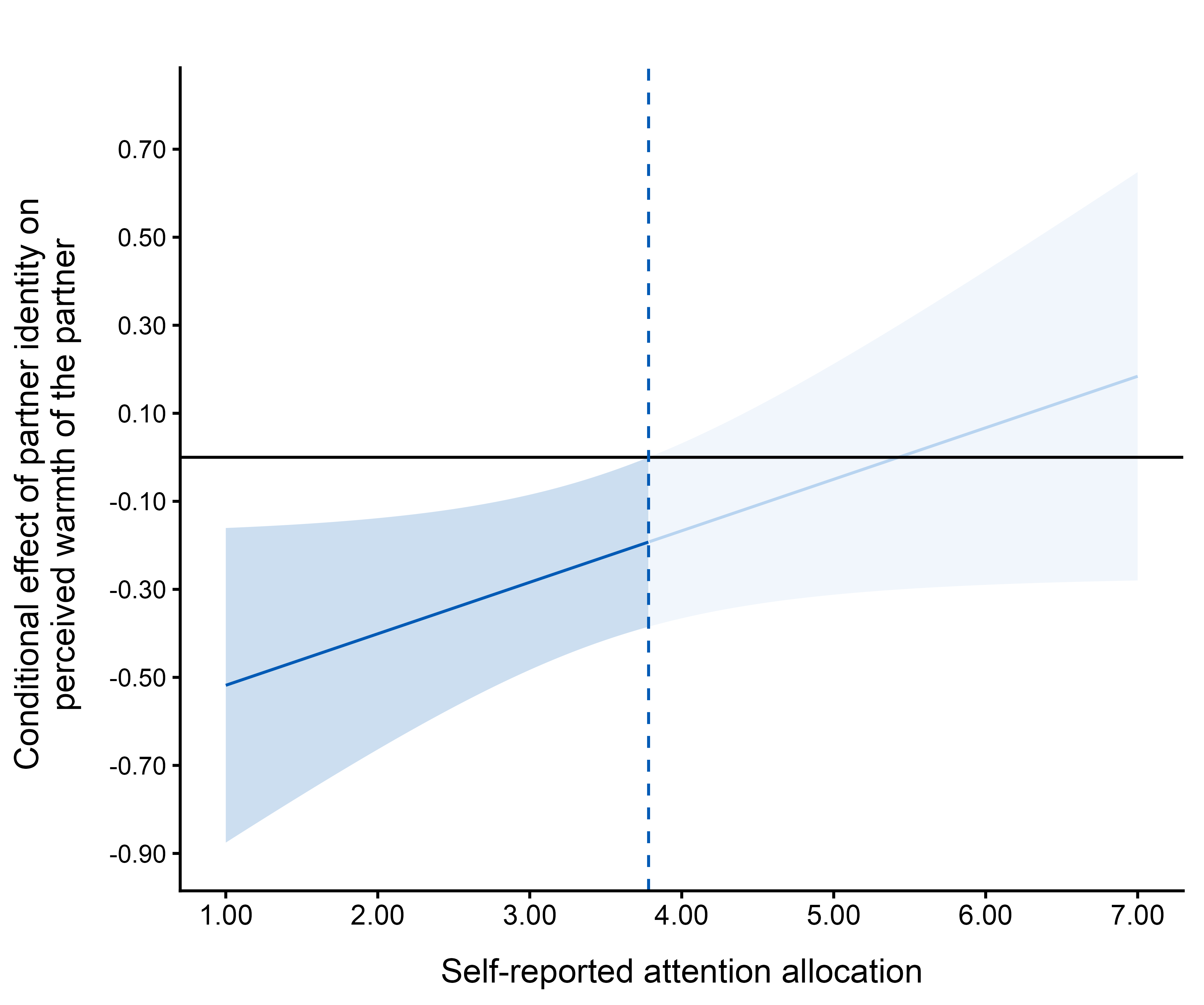}
			\end{subfigure}
			\hfill
			\begin{subfigure}[t]{0.31\linewidth}
				\centering
				\includegraphics[width=\linewidth]{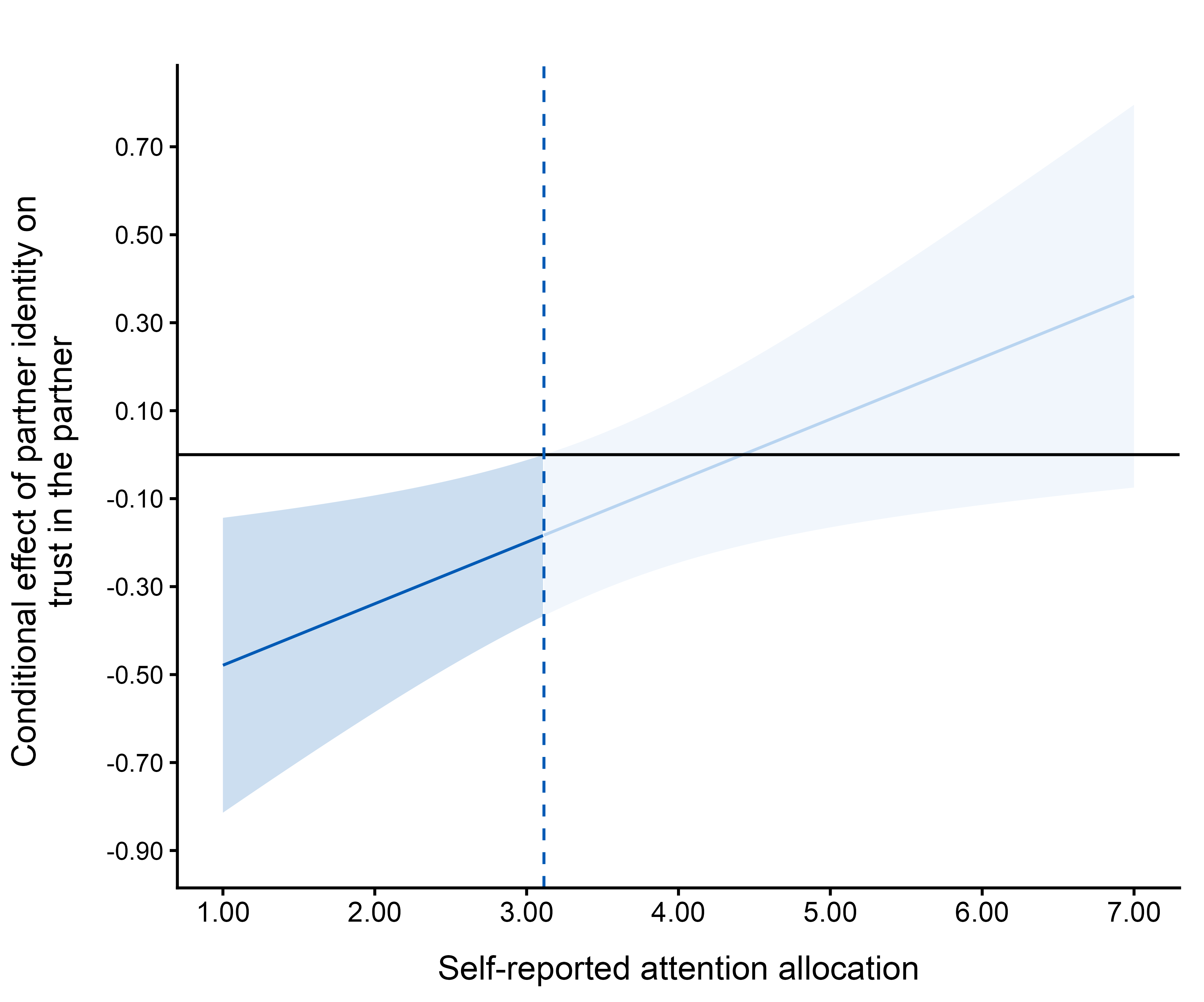}
			\end{subfigure}
			\hfill
			\begin{subfigure}[t]{0.36\linewidth}
				\centering
				\includegraphics[width=\linewidth]{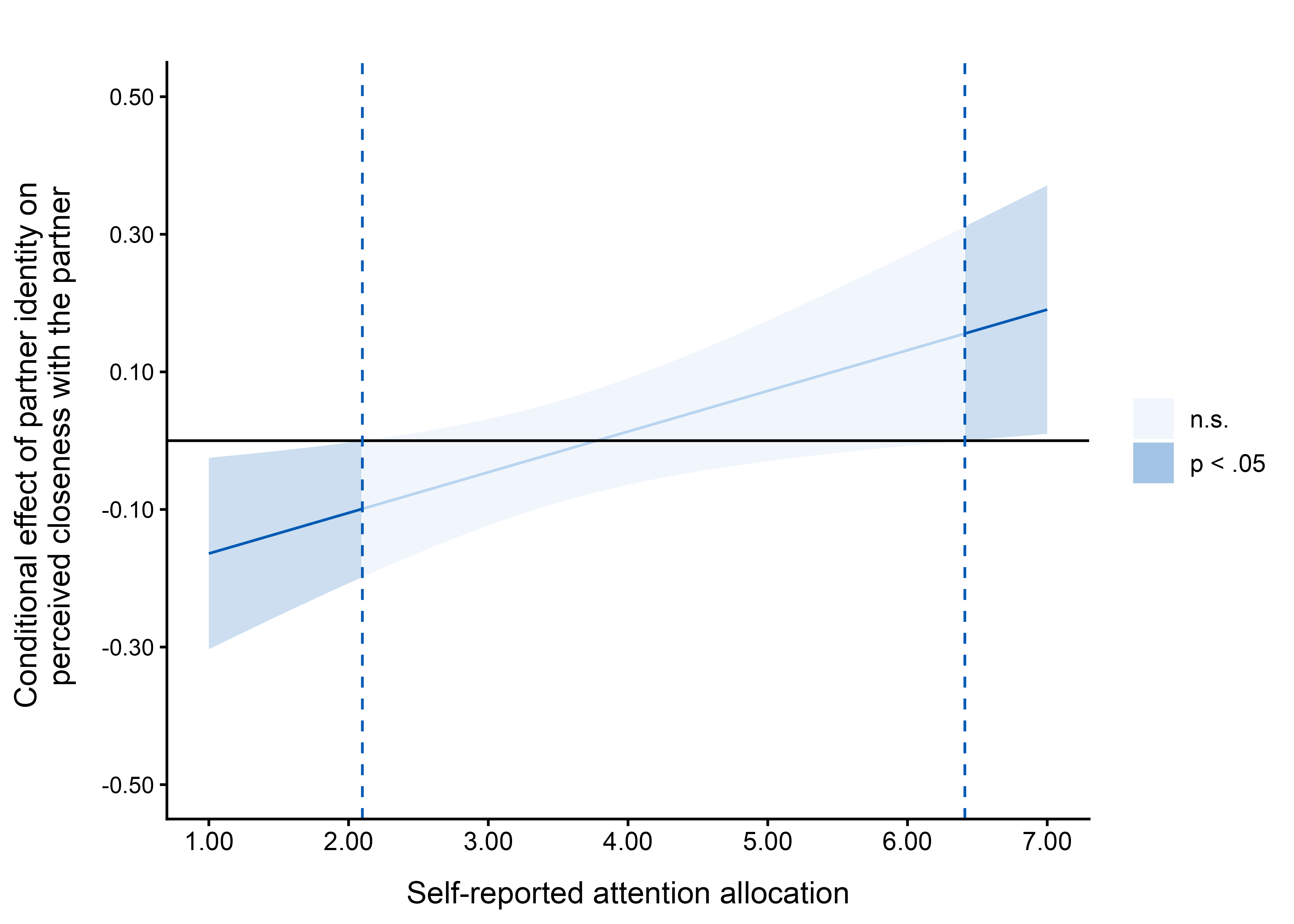}
			\end{subfigure}
		\end{minipage}%
	}
	\caption{Johnson--Neyman plots depicting the conditional effect of partner identity on perceived warmth, trust, and perceived closeness across values of self-reported attention allocation, with 95\% CIs. Participant counts across regions defined by the Johnson--Neyman thresholds (from left to right) were 136 and 105 for perceived warmth (threshold = 3.78), 113 and 128 for trust (threshold = 3.11), and 61, 158, and 22 for perceived closeness (thresholds = 2.10 and 6.41).}
	\label{fig:jn_aa_perceptions}
\end{figure}

Follow-up analyses using the Johnson--Neyman technique were conducted. As illustrated in Figure \ref{fig:jn_aa_perceptions}, participants in the AI condition reported significantly lower perceived warmth of the partner than those in the human condition at lower levels of self-reported attention allocation (below 3.78; i.e., when participants allocated relatively less attention to the partner/interaction than to the ranking task), but this effect was not significant at higher levels. Similarly, participants in the AI condition reported significantly lower trust in the partner than those in the human condition at lower levels of attention allocation (below 3.11), but not at higher levels. Participants in the AI condition reported significantly lower perceived closeness with the partner than those in the human condition at lower levels of attention allocation (below 2.10), but this pattern reversed at very high levels (above 6.41).

\paragraph{Positive attitudes towards AI as a moderator.}
To decompose the significant multivariate moderating effect of positive attitudes towards AI, follow-up univariate moderation GLMs were conducted for each perception variable. The interaction between partner identity and positive attitudes was significant for perceived warmth, \textit{F}(1, 232) = 15.70, \textit{p} < 0.001, $p_{BH}$ < 0.001, $\eta^2_p$ = 0.063; trust, \textit{F}(1, 232) = 21.65, \textit{p} < 0.001, $p_{BH}$ < 0.001, $\eta^2_p$ = 0.085; and perceived closeness, \textit{F}(1, 232) = 10.16, \textit{p} = 0.002, $p_{BH}$ = 0.002, $\eta^2_p$ = 0.042. 

\begin{figure}[H]
	\centering
	\makebox[\textwidth][c]{%
		\begin{minipage}{1.15\textwidth}
			\centering
			\begin{subfigure}[t]{0.31\linewidth}
				\centering
				\includegraphics[width=\linewidth]{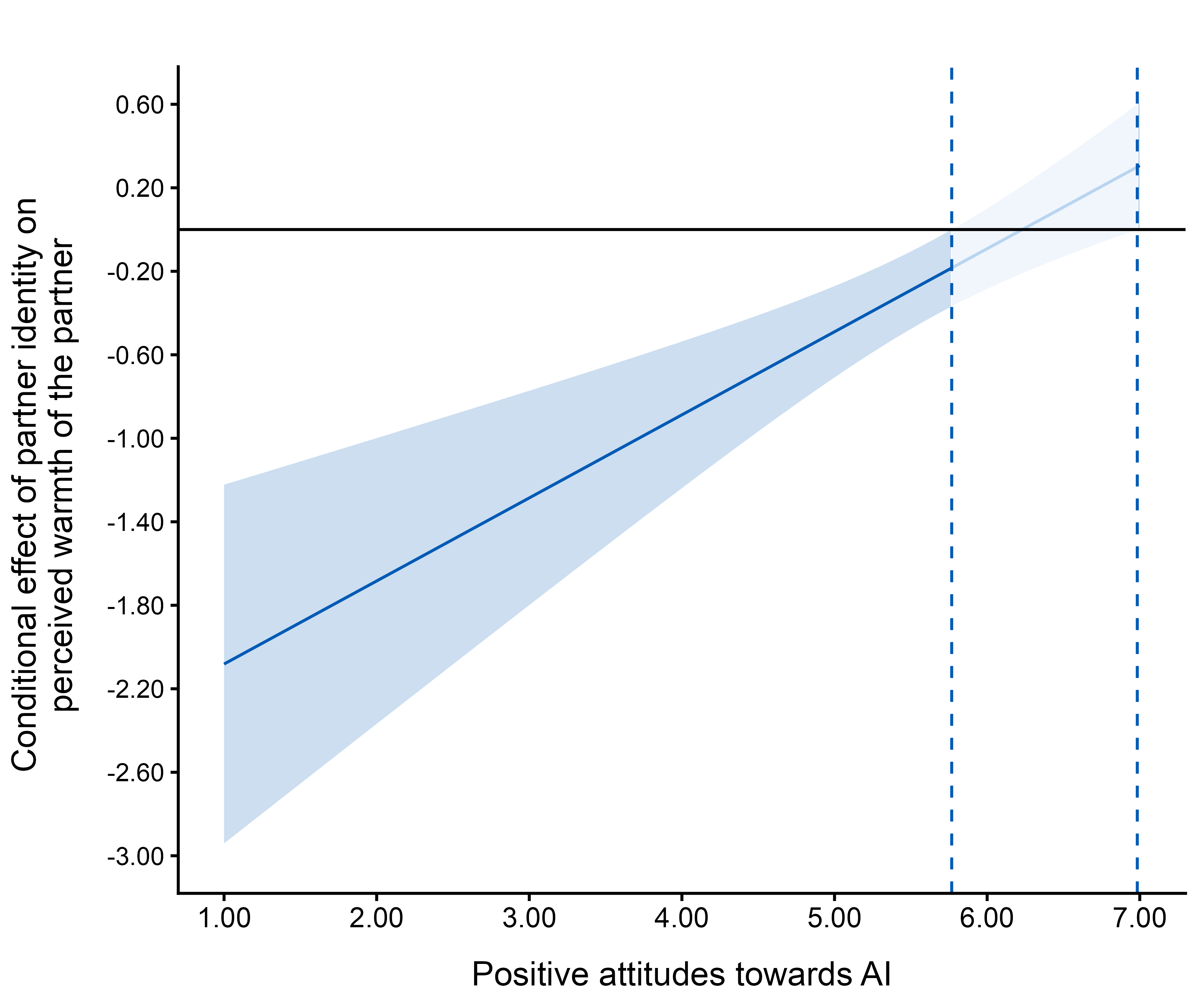}
			\end{subfigure}
			\hfill
			\begin{subfigure}[t]{0.31\linewidth}
				\centering
				\includegraphics[width=\linewidth]{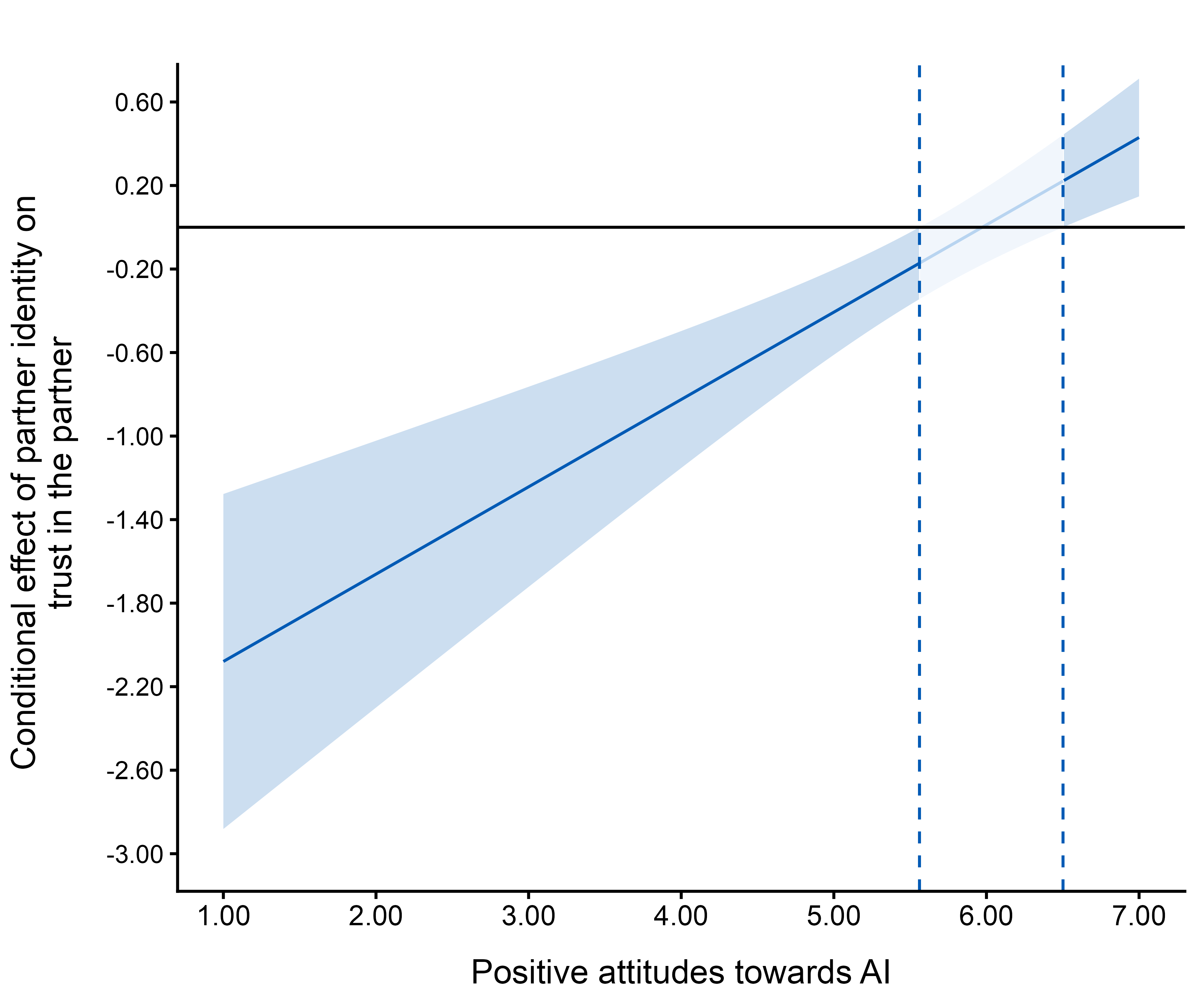}
			\end{subfigure}
			\hfill
			\begin{subfigure}[t]{0.36\linewidth}
				\centering
				\includegraphics[width=\linewidth]{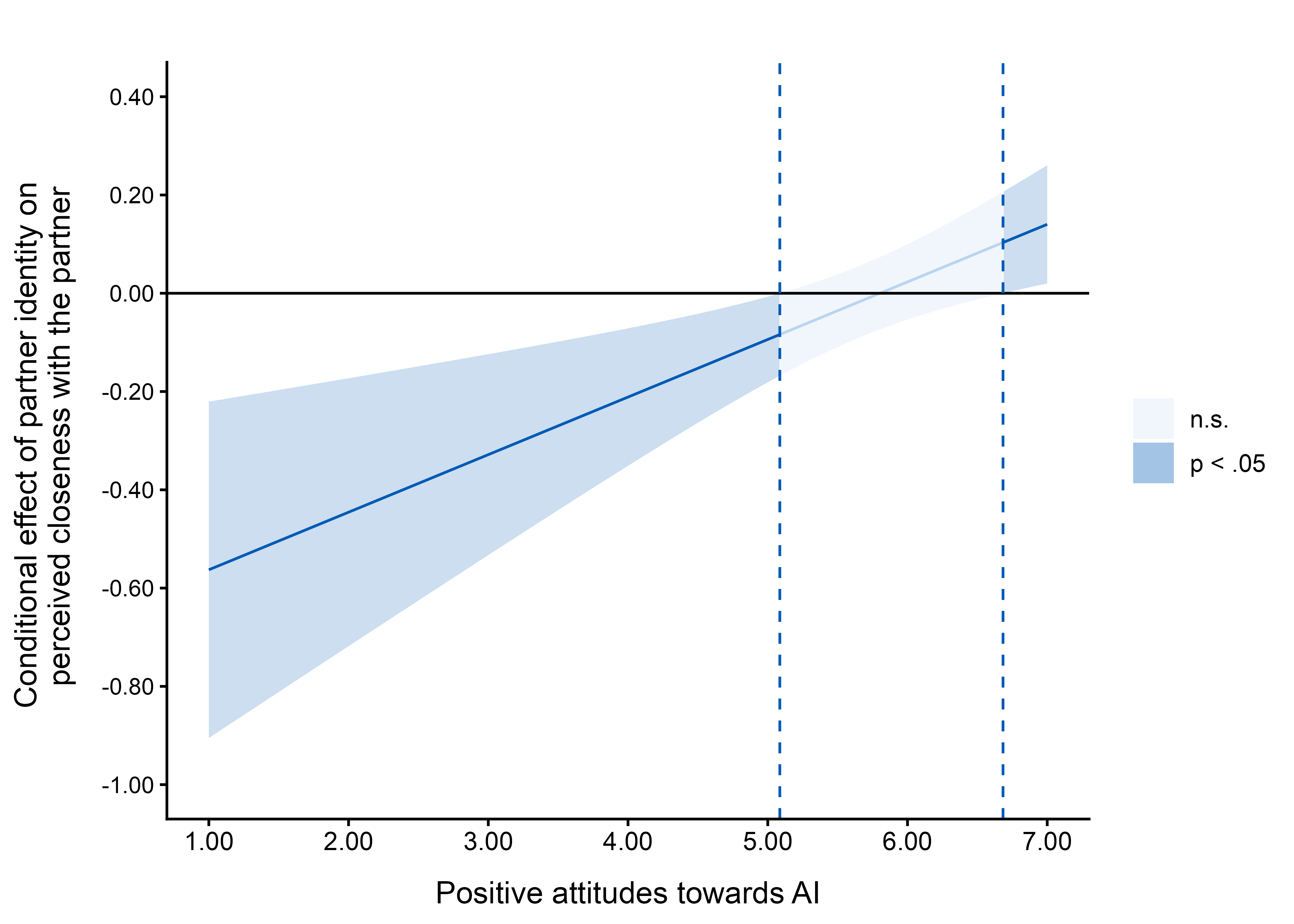}
			\end{subfigure}
		\end{minipage}%
	}
	\caption{Johnson--Neyman plots depicting the conditional effect of partner identity on perceived warmth, trust, and perceived closeness across values of positive attitudes towards AI, with 95\% CIs. Participant counts across regions defined by the Johnson--Neyman thresholds (from left to right) were 130, 71, and 40 for perceived warmth (threshold = 5.77 and 6.98), 109, 78, and 54 for trust (threshold = 5.56 and 6.50), and 71, 116, and 54 for perceived closeness (thresholds = 5.09 and 6.68).}
	\label{fig:jn_atpw_perceptions}
\end{figure}

Follow-up analyses using the Johnson--Neyman technique were conducted. As illustrated in Figure \ref{fig:jn_atpw_perceptions}, participants in the AI condition reported significantly lower perceived warmth, trust, and perceived closeness than those in the human condition at lower levels of positive attitudes towards AI (below 5.77, 5.56, and 5.09, respectively). However, these patterns reversed at very high levels of positive attitudes towards AI, above 6.98, 6.50, and 6.68, respectively.

\paragraph{Negative attitudes towards AI as a moderator.}
To decompose the significant multivariate moderating effect of negative attitudes towards AI, follow-up univariate moderation GLMs were conducted for each perception variable. The interaction between partner identity and negative attitudes was significant for perceived warmth, \textit{F}(1, 231) = 6.57, \textit{p} = 0.011, $p_{BH}$ = 0.017, $\eta^2_p$ = 0.028; and trust, \textit{F}(1, 231) = 9.02, \textit{p} = 0.003, $p_{BH}$ = 0.009, $\eta^2_p$ = 0.038; but not significant for perceived closeness, \textit{F}(1, 231) = 3.40, \textit{p} = 0.067, $p_{BH}$ = 0.067. 

\begin{figure}[H]
	\centering
	\makebox[\textwidth][c]{%
		\begin{minipage}{0.77\textwidth}
			\centering
			\begin{subfigure}[t]{0.455\linewidth}
				\centering
				\includegraphics[width=\linewidth]{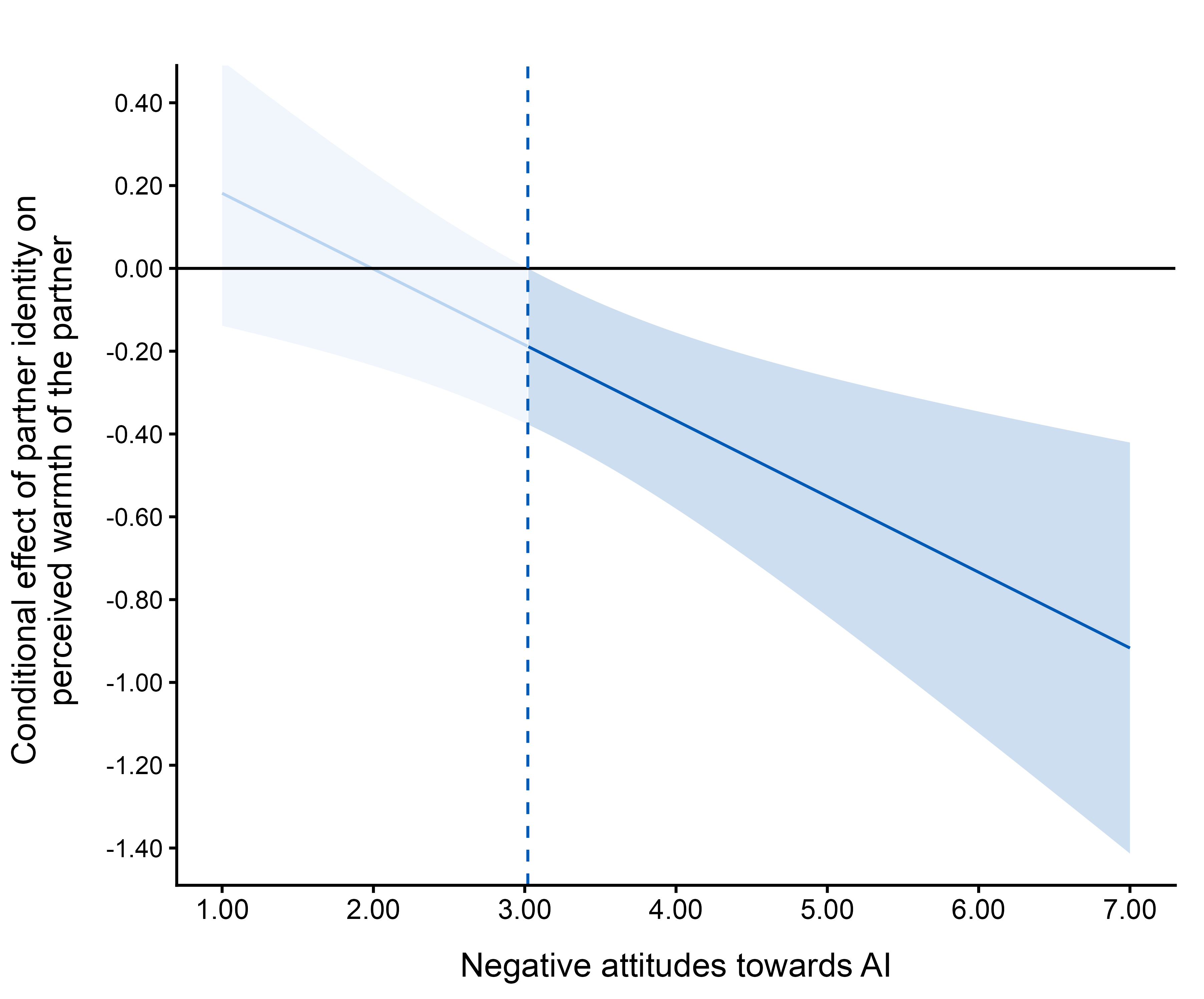}
			\end{subfigure}
			\hfill
			\begin{subfigure}[t]{0.525\linewidth}
				\centering
				\includegraphics[width=\linewidth]{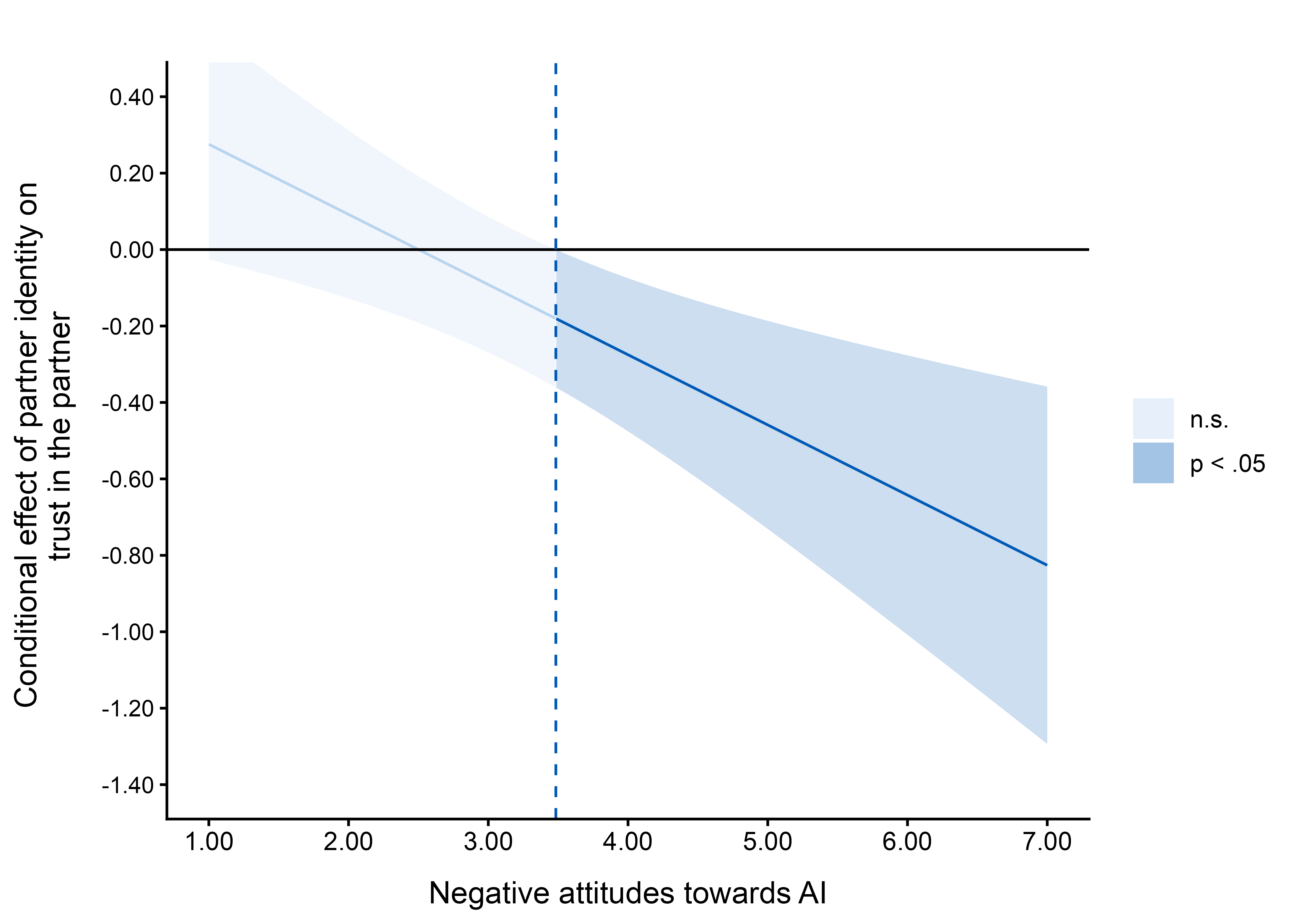}
			\end{subfigure}
		\end{minipage}%
	}
	\caption{Johnson--Neyman plots depicting the conditional effect of partner identity on perceived warmth and trust across values of negative attitudes towards AI, with 95\% CIs. Participant counts across regions defined by the Johnson--Neyman thresholds (from left to right) were 129 and 112 for perceived warmth (threshold = 3.02), and 139 and 102 for trust (threshold = 3.48).}
	\label{fig:jn_atn_perceptions}
\end{figure}

Follow-up analyses using the Johnson--Neyman techniques were conducted. As illustrated in Figure \ref{fig:jn_atn_perceptions}, participants in the AI condition reported significantly lower perceived warmth and trust than those in the human condition at higher levels of negative attitudes towards AI (above 3.02 and 3.48, respectively), but these effects were not significant at lower levels.

\paragraph{LLM usage satisfaction as a moderator.}
To decompose the significant multivariate moderating effect of LLM usage satisfaction, follow-up univariate moderation GLMs were conducted for each perception variable. The interaction between partner identity and usage satisfaction was significant for perceived warmth, \textit{F}(1, 232) = 8.85, \textit{p} = 0.003, $p_{BH}$ = 0.004, $\eta^2_p$ = 0.037; trust, \textit{F}(1, 232) = 13.39, \textit{p} < 0.001, $p_{BH}$ < 0.001, $\eta^2_p$ = 0.055; and perceived closeness, \textit{F}(1, 232) = 8.51, \textit{p} = 0.004, $p_{BH}$ = 0.004, $\eta^2_p$ = 0.035. 

\begin{figure}[H]
	\centering
	\makebox[\textwidth][c]{%
		\begin{minipage}{1.15\textwidth}
			\centering
			\begin{subfigure}[t]{0.31\linewidth}
				\centering
				\includegraphics[width=\linewidth]{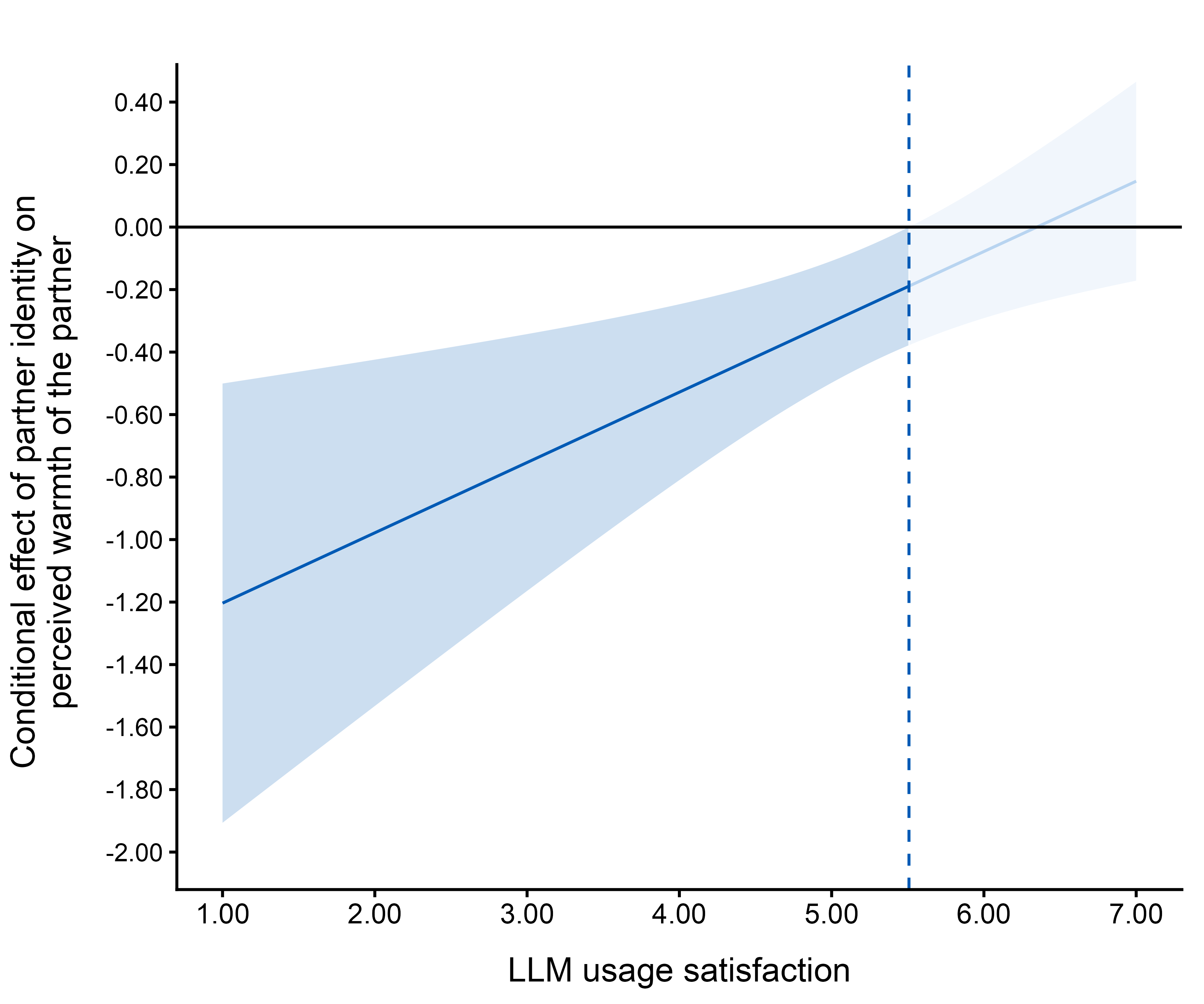}
			\end{subfigure}
			\hfill
			\begin{subfigure}[t]{0.31\linewidth}
				\centering
				\includegraphics[width=\linewidth]{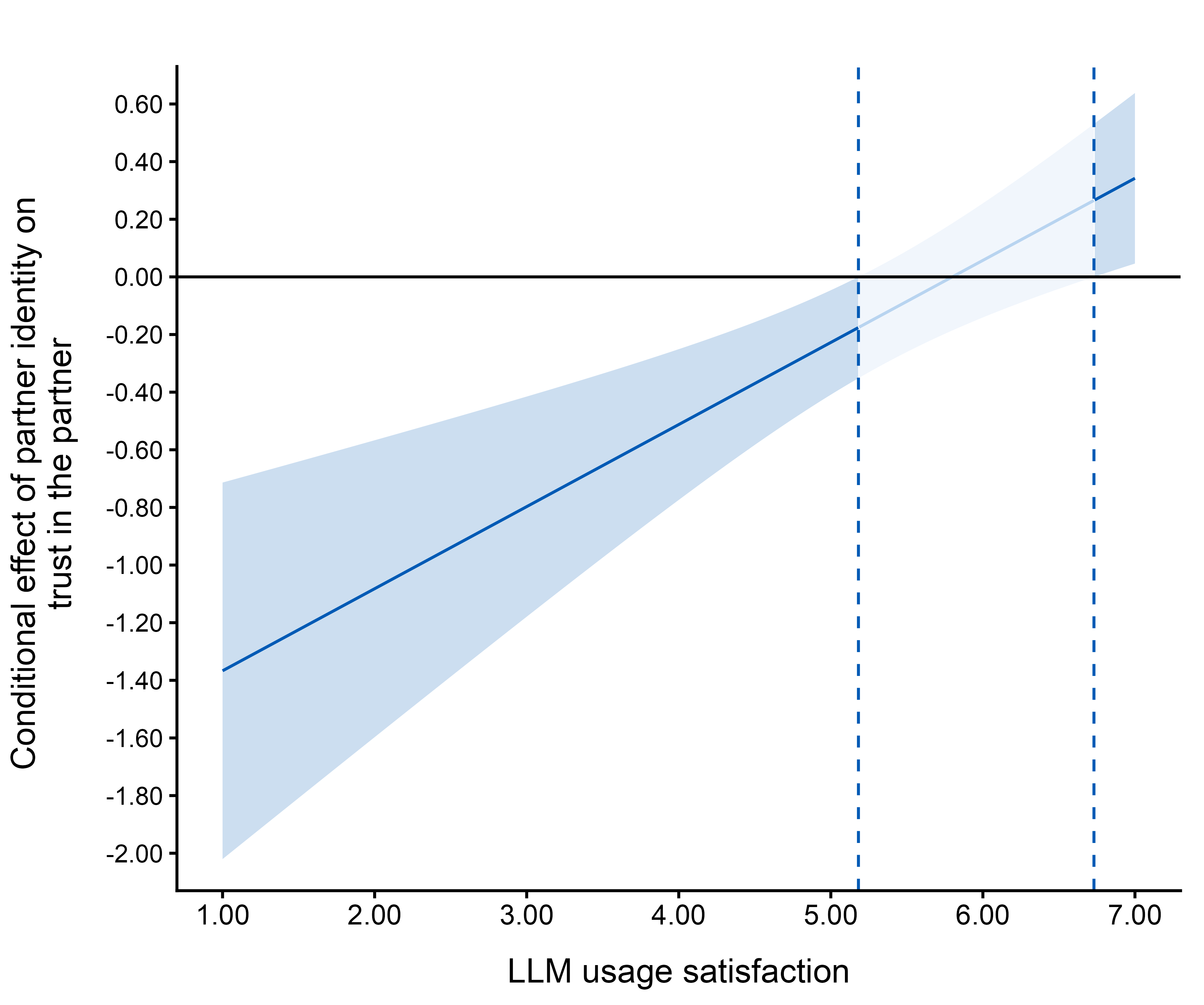}
			\end{subfigure}
			\hfill
			\begin{subfigure}[t]{0.36\linewidth}
				\centering
				\includegraphics[width=\linewidth]{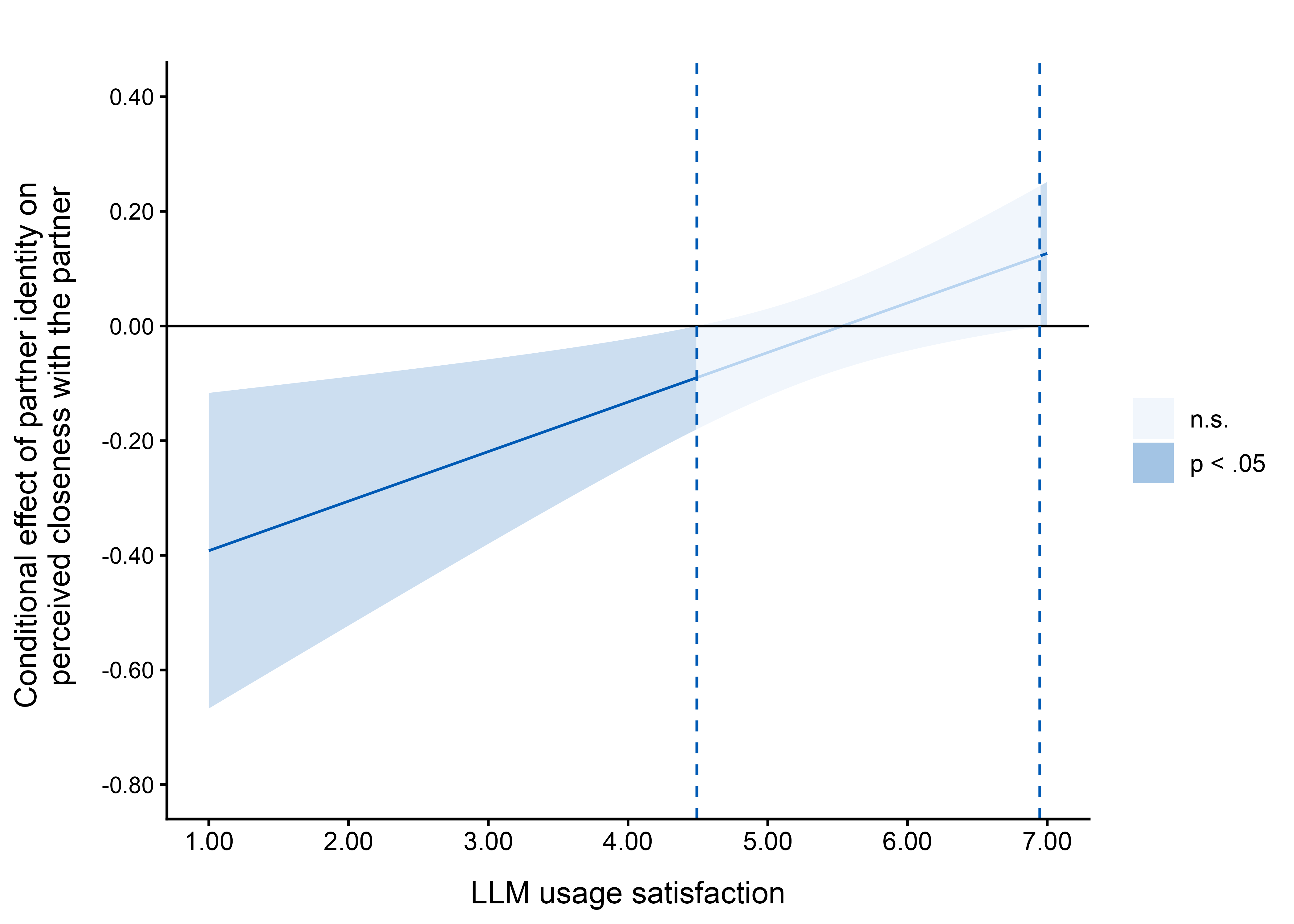}
			\end{subfigure}
		\end{minipage}%
	}
	\caption{Johnson--Neyman plots depicting the conditional effect of partner identity on perceived warmth, trust, and perceived closeness across values of LLM usage satisfaction, with 95\% CIs. Participant counts across regions defined by the Johnson--Neyman thresholds (from left to right) were 122 and 119 for perceived warmth (threshold = 5.51), 120, 79, and 42 for trust (threshold = 5.18 and 6.73), and 59, 140, and 42 for perceived closeness (thresholds = 4.49 and 6.95).}
	\label{fig:jn_usim_perceptions}
\end{figure}

Follow-up analyses using the Johnson--Neyman technique were conducted. As illustrated in Figure \ref{fig:jn_usim_perceptions}, participants in the AI condition reported significantly lower perceived warmth than those in the human condition at lower levels of LLM usage satisfaction (below 5.51), but not at higher levels. In addition, participants in the AI condition reported significantly lower trust and perceived closeness than those in the human condition at lower levels of LLM usage satisfaction (below 5.18 and 4.49, respectively), but these patterns reversed at very high levels (above 6.73 and 6.95, respectively).

\paragraph{Agreeableness as a moderator.}
To decompose the significant multivariate moderating effect of agreeableness, follow-up univariate moderation GLMs were conducted for each perception variable. The interaction between partner identity and agreeableness was significant for perceived warmth, \textit{F}(1, 232) = 8.66, \textit{p} = 0.004, $p_{BH}$ = 0.005, $\eta^2_p$ = 0.036; and trust, \textit{F}(1, 232) = 8.88, \textit{p} = 0.003, $p_{BH}$ = 0.005, $\eta^2_p$ = 0.037; but not significant for perceived closeness, \textit{F}(1, 232) = 3.18, \textit{p} = 0.076, $p_{BH}$ = 0.076. 

\begin{figure}[H]
	\centering
	\makebox[\textwidth][c]{%
		\begin{minipage}{0.77\textwidth}
			\centering
			\begin{subfigure}[t]{0.45\linewidth}
				\centering
				\includegraphics[width=\linewidth]{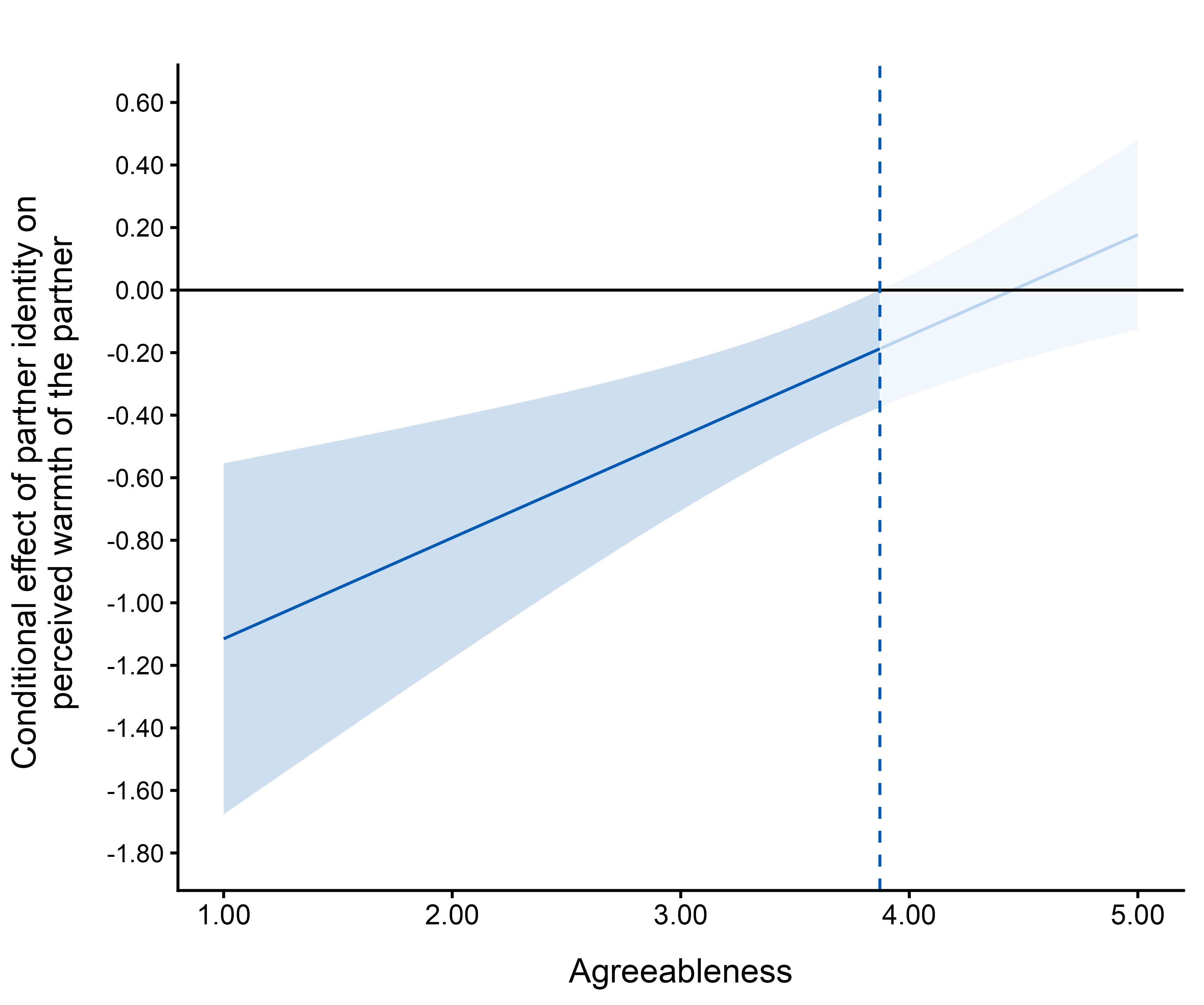}
			\end{subfigure}
			\hfill
			\begin{subfigure}[t]{0.53\linewidth}
				\centering
				\includegraphics[width=\linewidth]{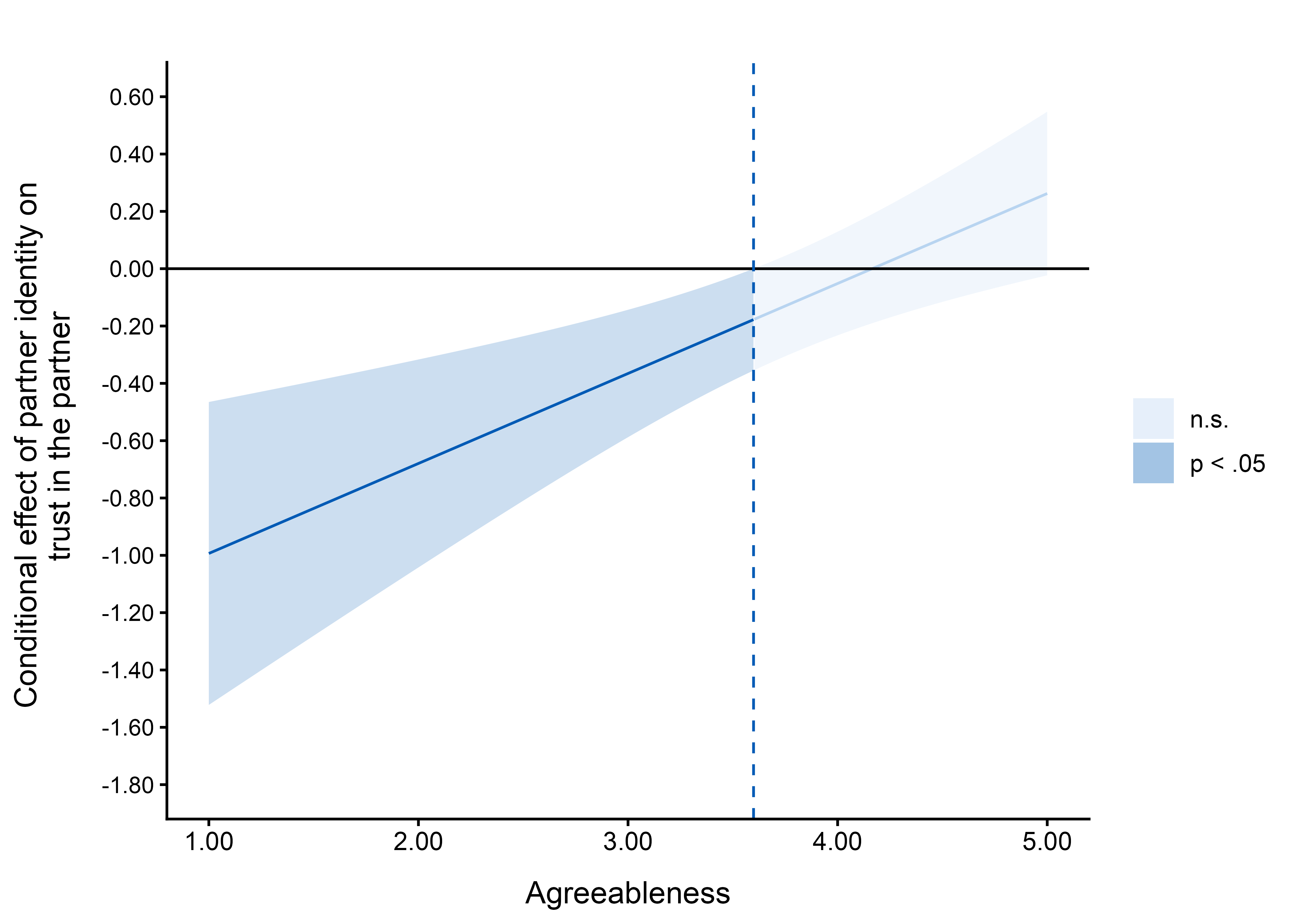}
			\end{subfigure}
		\end{minipage}%
	}
	\caption{Johnson--Neyman plots depicting the conditional effect of partner identity on perceived warmth and trust across values of agreeableness, with 95\% CIs. Participant counts across regions defined by the Johnson--Neyman thresholds (from left to right) were 113 and 128 for perceived warmth (threshold = 3.87), and 113 and 128 for trust (threshold = 3.60).}
	\label{fig:jn_bfa_perceptions}
\end{figure}

Follow-up analyses using the Johnson--Neyman technique were conducted. As illustrated in Figure \ref{fig:jn_bfa_perceptions}, participants in the AI condition reported significantly lower perceived warmth and trust than those in the human condition at lower levels of agreeableness (below 3.87 and 3.60, respectively), but these effects were not significant at higher levels.

\subsection{Supplementary analyses}
The primary analyses testing the main effects of partner identity were repeated without covariate adjustment and yielded consistent results (Supplementary Section S9). Bayesian sensitivity checks using an alternative Student-\textit{t}(3, 0, 1) prior also yielded consistent results (Supplementary Section S10), indicating that the evidence regarding the effects of partner identity was robust to prior specification. Moreover, complete-case analyses involving LLM usage satisfaction yielded results consistent with the primary analyses using imputed data (Supplementary Section S11).

There was no significant multivariate effect of partner identity on the four derived metrics of task-relevant collaborative behaviour: information share--elicit balance, length-adjusted reasoning share, positive alignment, and critical engagement (Supplementary Section S12). This pattern is in line with the primary analyses, which found no significant effects of partner identity on \textit{stay on task}, \textit{elicit information}, \textit{share information}, or \textit{acknowledge} behaviours.

Supplementary analyses within the human condition compared participants who passed the manipulation check (MC) by accepting the human framing of the partner (\textit{n} = 100; 68.03\%) with those who failed the MC by identifying the partner as AI (\textit{n} = 47; 31.97\%) (Supplementary Section S13). No significant differences by MC status (passed vs. failed) were found in the collaboration process, task performance improvement, or subjective collaboration experience. However, participants who identified the partner as AI perceived the partner as significantly less warm and reported significantly lower trust than those who accepted the human framing, whereas perceived closeness did not differ significantly. It should be mentioned that, because MC status was not experimentally assigned and was assessed after perception variables, the direction of these associations cannot be determined: participants may have evaluated the partner less positively because they identified it as AI despite the human framing, or their partner perceptions may have informed their identity judgement. No straightforward explanation for the MC-status differences in perceived warmth and trust emerged from the examined variables, as MC status was not significantly associated with self-reported attention allocation, AI-related orientation, dispositional traits, or demographics. This does not rule out unmeasured user characteristics or more subtle sources of difference though. 

Finally, supplementary analyses were conducted across all participants (\textit{N} = 289) by assigned condition (AI vs. human), estimating the effect of identity framing (Supplementary Section S14). The overall pattern of results was consistent with that observed in the primary analyses. Identity framing had a significant multivariate effect on manually coded collaborative behaviours; follow-up analyses showed that participants under the identity framing of AI engaged in \textit{maintain communication} behaviours less frequently than those under the identity framing of human. A significant multivariate effect was also found for automated communicative indicators, though none of the individual indicators remained significant after BH correction. No significant effects of identity framing were found in task performance improvement, subjective collaboration experience, or perceptions of the partner.

\section{Discussion}
\subsection{Task-oriented collaboration with reduced relational investment}
Compared with participants collaborating with the human-framed partner, those collaborating with the AI-disclosed partner engaged in \textit{maintain communication} behaviour less frequently, whereas no significant differences emerged in \textit{stay on task}, \textit{elicit information}, \textit{share information}, or \textit{acknowledge} behaviours. Supplementary task-relevant collaboration metrics (i.e., information share--elicit balance, length-adjusted reasoning share, positive alignment, and critical engagement) similarly showed no significant effects of partner identity. These findings suggest sustained task-oriented engagement but reduced emphasis on the social and interpersonal aspects of collaboration with the AI-disclosed partner. This pattern aligns with evidence of less self-disclosure and comfort when the partner was introduced as a chatbot (vs. human) \parencite{warren-smith_knowledge_2025}, and reduced relationship building when the partner was labelled as AI (vs. human) \parencite{kleinert_ai_2026}. Similarly, \textcite{ju_collaborating_2025} found that participants produced fewer social and emotional messages when collaborating with a GPT-4o-powered agent than with another human. Participants may have perceived \textit{maintain communication} behaviours as more relevant when interacting with another human than with an artificial agent, whose continued collaboration was less dependent on reassurance, rapport building, or other forms of relational maintenance. Therefore, the lower frequency of these behaviours should not be interpreted as a deficit in collaboration quality. 

Furthermore, partner identity influenced the overall communicative style of participants. Participants in the AI condition appeared to produce shorter, more semantically dense turns containing more semantically new content, although none of these specific indicator-level differences remained significant after BH correction. These exploratory patterns align with evidence of shorter responses and verbal exchanges under AI labelling \parencite{kleinert_ai_2026, qin_covert_2026}. Similarly, users communicated with LLM assistants in a terser and more direct manner than with humans, without differing significantly in substantive informativeness or explicitness \parencite{zhang_mind_2025}. When turns involved more semantically compressed and novel content, the partner may have taken up only part of that content, contributing to lower semantic impact. This interpretation is informed by the negative correlations between semantic impact and both newness and communication density (\textit{r} = -0.472 and -0.603, respectively), together with the partner's 80-token response limit. 

These findings suggest that partner identity had limited effects on the core epistemic and coordinative aspects of task-oriented collaboration, while altering relational investment and the overall communicative style.

\subsection{Functional and experiential convergence across partner identities}
Participants showed a large improvement in task performance from before to after collaboration, regardless of partner identity (Hedges' \textit{g} = 0.830). The interaction between partner identity and ranking time was not significant, with substantial Bayesian support for its absence. Collaborating with an AI-disclosed partner thus yielded comparable objective outcomes to collaborating with a human-framed partner. This finding aligns with \citeauthor{zhou_systematic_2026}'s (\citeyear{zhou_systematic_2026}) meta-analysis showing strong Bayesian support for the null partner effect on objective task performance, and provides further evidence of functional convergence in collaboration with AI-disclosed and human-framed partners.

Partner identity also had no significant effect on subjective collaboration experience, with substantial Bayesian support. Consistent with \citeauthor{zhou_systematic_2026}'s (\citeyear{zhou_systematic_2026}) meta-analysis showing substantial Bayesian support for the absence of a partner effect on interaction satisfaction, this study provides further evidence of experiential convergence across partner identities. This null effect is notable given that participants showed less relational investment when collaborating with the AI-disclosed partner, but reported comparable collaboration experiences. One possible explanation is that preserved task-relevant collaborative behaviours were sufficient to sustain subjective experience, while reduced relational maintenance was not salient enough to register as a meaningful difference. Research on task-oriented chatbots similarly linked successful task completion, interaction efficiency, and information quality to greater user satisfaction, whereas the contribution of chatbot empathy varied across contexts \parencite{rese_perceived_2024, liu_can_2023}. Alternatively, participants may have adjusted their expectations when collaborating with the AI-disclosed partner, making reduced relational investment feel appropriate.

Overall, these findings indicate that partner identity influenced how collaboration was socially conducted more than whether it functioned effectively or was experienced positively.

\subsection{Conditional social-relational effects of partner identity}
The multivariate effect of partner identity on perceptions of the partner was not significant. Bayesian evidence was substantial for the absence of an effect of partner identity on trust, perceived closeness, and perceived competence (assessed as a dimension of the trust measure), but was ambiguous regarding its effect on perceived warmth. \citeauthor{zhou_systematic_2026}'s (\citeyear{zhou_systematic_2026}) meta-analysis provided substantial support for the null partner effect on perceived partner relational qualities, and ambiguous support for the null effect on subjective trust. Moreover, while the overall partner effects on perceived likeability and competence favoured human partners, these differences were diminished when agent and human partners had matched appearances. The current study controlled the partner more closely by varying its assigned identity while retaining the same underlying system, and yielded findings broadly consistent with this meta-analytic evidence. 

Whereas the average effect showed that partner identity did not reliably alter how the partner was evaluated, exploratory moderation analyses suggested that the effect was not uniform across participants. The social-relational effects of partner identity varied with self-reported attention allocation, AI-related orientation, and agreeableness.

Self-reported attention allocation moderated the effect of partner identity on all three perception variables. At lower levels of attention allocation, participants perceived the AI-disclosed partner as less warm, trustworthy, and close than the human-framed partner. These differences were not significant at higher levels, and the estimated effect on perceived closeness reversed at very high levels. Self-reported attention allocation may serve as a proxy for partner-oriented engagement during collaboration, with greater attention providing a richer basis of social information for forming impressions of the partner. Participants attending less to the partner/interaction may have relied more heavily on the disclosed identity as a basis for evaluation, whereas those attending more may have drawn on individuating information from the partner's behaviour, potentially attenuating identity-based expectations. This accords with \citeauthor{fiske_continuum_1990}'s (\citeyear{fiske_continuum_1990}) continuum model of impression formation, which proposes that greater attention to target-specific attributes enables impression formation to shift from category-based to more individuated processing. \citeauthor{jiang_humans_2025}'s (\citeyear{jiang_humans_2025}) work also found that initial bias against AI partners can be revised through repeated interactions providing behavioural evidence of their trustworthiness.

Several aspects of AI-related orientation, including positive and negative attitudes towards AI as well as LLM usage frequency and satisfaction, also moderated the effects of partner identity. Participants with less positive attitudes towards AI or lower satisfaction with prior LLM use tended to perceive the AI-disclosed partner as less warm, trustworthy, and close than the human-framed partner. Participants with more negative attitudes towards AI similarly perceived the AI-disclosed partner as less warm and trustworthy. These differences were not significant at more favourable levels of AI-related orientation, with some estimated reversals at very high levels of positive attitudes or usage satisfaction. Moreover, LLM usage frequency moderated the effect of partner identity on \textit{maintain communication} behaviour. Less frequent users engaged in less relational maintenance with the AI-disclosed partner than with the human-framed partner, whereas this difference was not significant among more frequent users. Greater prior LLM experience may have made relational maintenance with AI feel more interactionally appropriate. This is compatible with evidence linking more frequent AI chatbot use to more positive affective responses towards AI \parencite{cao_does_2025}, and suggesting that relational engagement with chatbots develops gradually across long-term interactions \parencite{skjuve_longitudinal_2022}. 

Agreeableness, one of the Big Five personality traits, moderated the effects of partner identity on perceived warmth and trust. Participants lower in agreeableness perceived the AI-disclosed partner as less warm and trustworthy than the human-framed partner, while those higher in agreeableness showed no significant differences. Agreeableness reflects a dispositional tendency towards compassion, cooperation, and positive regard for others. It is possible that more agreeable participants extended this interpersonal disposition to the AI-disclosed partner, more readily perceiving it as warm and trustworthy. This interpretation is consistent with psychological research showing that agreeableness was associated with a general tendency to perceive others more positively \parencite{wood_perceiver_2010}. Human--agent interaction research also found that participants higher in agreeableness evaluated conversations with artificial agents more favourably \parencite{stoyanchev_understanding_2022}, and displayed greater reciprocity towards both agent and human partners in trust games \parencite{upadhyaya_bot_2023}. However, the relatively low reliability of the agreeableness measure ($\omega$ = 0.50) warrants caution, though this is not unexpected for a two-item measure \parencite{xiao_revisiting_2024, rammstedt_measuring_2007}. Further research using more comprehensive measures is needed to verify these findings.

Across the moderation findings, a coherent pattern emerged: AI identity disclosure was associated with less positive perceptions of the partner among participants who were less attentive to the partner/interaction, less favourably oriented towards AI, or lower in agreeableness. Reduced relational maintenance with the AI-disclosed partner was also observed among participants with less frequent prior LLM use. These differences were not significant and occasionally reversed for those with more favourable orientations or greater attention to the partner/interaction. However, attention allocation and AI-related orientation were self-reported after the interaction and may have been influenced by participants' experiences during collaboration and subject to recall bias. Given this limitation and the exploratory nature of the analyses, the estimated conditional effects, particularly reversals at extreme values, require future replication.

\subsection{Limitations}
These findings should be interpreted in light of study limitations. First, partner identity was manipulated by presenting the same LLM-powered chatbot as either AI or human, without involving real human partners. Therefore, the observed effects reflect participants' beliefs about the partner's identity rather than its actual nature. Because the manipulation check was administered only after collaboration, it could not establish whether these beliefs remained stable throughout the interaction; participants may have experienced moments of uncertainty or suspicion during collaboration.

Second, the generalisability of the findings is limited in several respects. The NASA Moon Survival Task involved symmetric collaborative roles, without differentiated expertise or access to distinct information. The partner was designed to behave like a regular participant, lacking access to expert knowledge and displaying human-like imperfect reasoning patterns. Therefore, it remains unclear whether similar patterns would emerge in group collaborations or tasks involving asymmetric expertise, complementary information, or differentiated responsibilities \parencite{choi_read_2026, stasser_collective_2020, oneill_humanautonomy_2022}. Additionally, the collaboration took place online via a text-based chat interface. The findings may not generalise to face-to-face or voice-based settings, where additional social cues could make partner identity more salient. A single session may also be insufficient for certain social-relational responses to develop fully \parencite{araujo_speaking_2024}, and effects may differ in longer-term collaborations.

Third, attention allocation was measured through self-report after collaboration. This measure captured participants' reflections on how they distributed their attention between the ranking task and the partner/interaction, but it could not capture moment-to-moment changes in attention during the conversation. It could also have been affected by recall bias \parencite{shiffman_ecological_2008}. However, repeated assessments during the task could interrupt the natural flow of collaboration, while more direct measures such as eye tracking would require a more controlled setting \parencite{patterson_methodological_2025}. Future research should examine the moderating effect of attention allocation using more robust measures. 

Fourth, the study recruited participants with at least a high-school diploma or equivalent. This criterion was intended to increase the likelihood that participants could meaningfully engage with the task and study material, but it limits the generalisability of the findings to adults with lower levels of formal education. The overall sample also displayed generally favourable attitudes towards AI and moderate levels of AI knowledge and experience with LLMs. These characteristics were not imposed as eligibility criteria, but they nevertheless describe the population from which the current findings were obtained. The findings may thus not generalise to populations with substantially lower familiarity with AI or greater scepticism towards these technologies.

Fifth, system prompts were designed to match partner dialogue structures, task roles, and knowledge constraints between conditions, differing only in identity disclosure and instructions required to maintain the assigned identity. However, the adaptive nature of the interaction means that prompt-level matching does not necessarily ensure equivalent realised partner behaviour (see Supplementary Section S15 for an exploratory comparison of linguistic features in partner outputs). Finally, the analyses focused on individual participants rather than dyadic interactions, despite the availability of full chat logs from both participants and partners. Future work could provide a richer account of collaboration as a joint process.

\subsection{Methodological strengths}
Despite its limitations, this study has several methodological strengths. A key strength lies in the identity-deception paradigm. Conventional comparisons between human--agent and human--human dyads are informative, but partner identity is often confounded with differences in behaviour, capabilities, and embodiment \parencite{zhou_systematic_2026, drouin_is_2022}. By using matched model configurations that differed only in identity disclosure and identity-related instructions, this study enabled a more controlled test of the effects of partner identity. The identity manipulation was credible to a substantial proportion of participants: 68.03\% of those in the human condition identified the partner as another human participant despite interacting with an LLM-powered chatbot. Among those who instead identified the partner as AI, fast responses were a commonly reported reason. This reflected a design trade-off informed by pilot testing, which indicated that quicker responses were appreciated, whereas longer waits online could make the task tedious and disengaging.

Unlike rule-based chatbots or human confederates following predetermined scripts, the LLM-powered partner could respond dynamically to participants, preserving the reciprocal and emergent nature of collaboration. Variation in generated responses was deliberately retained through a model temperature of 0.7, reflecting the inherent variability of naturalistic interaction. Random allocation, a sizeable sample, and matched model configurations between conditions helped minimise systematic differences introduced by the chatbot design. This design thus balanced experimental control with the naturalism of contemporary human--LLM interaction.

In addition, the study was designed to promote sustained engagement through an interactive and gamified task experience. Several participants voluntarily contacted the research team to express their enjoyment of the study (see Supplementary Section S16 for examples). These comments do not constitute systematic evidence of engagement or data quality, but they illustrate that the study design supported a positive participant experience.

Collaboration was assessed using a multi-method approach. The collaboration process was examined through both manually coded collaborative behaviours and automated communicative indicators, while outcome variables encompassed objective task performance, subjective collaboration experience, and perceptions of the partner. Frequentist analyses were complemented by Bayesian approaches and sensitivity checks. 

Finally, the study benefited from demographic and geographic diversity, with more than half of participants identifying as non-White (50.62\%) and approximately one third residing in non-WEIRD countries (33.20\%). This extends the current findings beyond the predominantly White, WEIRD samples that characterise much of the existing human--agent interaction literature \parencite{peters_cultural_2024, linxen_how_2021, lim_social_2021}, although the sample was not representative of the general population.

\subsection{Implications}
This study reveals a theoretically important dissociation across three levels of collaboration analysis: process, function, and experience. Participants engaged in less relational maintenance with the AI-disclosed partner than with the human-framed partner, despite comparable task performance improvements and subjective collaboration experience. This pattern highlights the importance of distinguishing these levels when theorising human--agent collaboration. The process-level results also provide behavioural evidence consistent with the instrumental--intrinsic value distinction proposed in \citeauthor{zhou_systematic_2026}'s (\citeyear{zhou_systematic_2026}) meta-analysis: while task-relevant collaborative behaviours did not differ significantly, participants engaged less in non-instrumental social-relational work with AI-disclosed than with human-framed partners. Although reduced relational maintenance does not directly demonstrate that participants afforded the AI-disclosed partner less intrinsic value, it suggests that functional engagement can be sustained while relational investment is selectively reduced.

This study suggests the need to refine existing theoretical frameworks for human--agent interaction to incorporate user heterogeneity. Existing literature has often focused on agent-side factors, such as agent capabilities and human-like social cues \parencite[e.g.,][]{hauptman_adapting_2024, roesler_meta-analysis_2021, klein_effects_2025, glikson_human_2020}. However, the exploratory moderation findings show the user-contingent nature of social responding. The social-relational effects of partner identity varied with users' AI-related orientation, agreeableness, and attention allocation during collaboration, with disadvantages from AI identity disclosure emerging at some levels of these variables but diminishing at others. These findings highlight the importance of accounting for user heterogeneity in conceptual frameworks, without assuming a homogeneous user population.

Furthermore, the study supports a social-categorisation account of human--agent interaction \parencite{bransky_designing_2026, seaborn_social_2025}. By assigning the LLM-powered chatbot an AI or human identity, this study shows that AI--human categorisation was psychologically consequential but conditional: its effects differed across response types and varied with users' orientations, dispositions, and attention allocation. This accords with \citeauthor{seaborn_social_2025}'s (\citeyear{seaborn_social_2025}) argument that artificial agents' identities are presently assigned and interpreted primarily by humans, with the salience and consequences of categorisation depending on the user and interactional context. In online collaboration, where physical embodiment and visual cues are limited or absent, partner identity may function as an interpretive frame through which partner behaviour is understood. The current findings also extend pre-GenAI meta-analytic evidence of functional and experiential convergence between human--agent and human--human interactions \parencite{zhou_systematic_2026} to collaboration with an LLM-powered chatbot under AI and human identities. However, partner identity affected participants' relational maintenance and their overall communicative style. This points to selective convergence across response types amid advances in agent technology. Overall, these findings suggest a dynamic social-categorisation account in which the salience and consequences of AI--human categorisation may evolve with shifts in user interpretations and advances in AI capabilities.

This study also has implications for the design of artificial agents as collaborators. First, the use of temporary deception in this study should not be interpreted as endorsing deceptive agent design. The deception was employed solely for research purposes under ethical approval, followed by full debriefing. Although a substantial proportion of participants in the human condition accepted the human framing, demonstrating that such misrepresentation is technically feasible, this very feasibility underscores the importance of transparency in agent design. The study's findings support the viability of transparent AI identity disclosure: partner identity did not significantly affect task performance improvement or subjective collaboration experience, indicating no evident functional or experiential costs of disclosure. Supplementary analyses of MC status within the human condition found that participants who identified the partner as AI perceived the partner as less warm and trustworthy than those who accepted the human framing. One possible interpretation is that participants who identified the partner as AI experienced a mismatch between the assigned framing and their own judgement, contributing to less positive perceptions. This pattern highlights that identity concealment or ambiguity may pose risks to how users evaluate their agent collaborators.

Moreover, transparency should extend beyond simply labelling a collaborator as AI to explaining its role, capabilities, and limitations. While the current study held the chatbot's capabilities constant and configured it to behave like a regular human participant, this may not be the case in real-world deployments, particularly as technological advances have enabled AI to surpass human performance in specific domains \parencite[e.g.,][]{luo_large_2024, mittelstadt_large_2024, aygun_ai_2026, brodeur_performance_2026}. Designers should carefully determine whether to deploy agents with capabilities that exceed, match, or fall short of those of their human collaborators, as these decisions are likely to shape how users engage with them and calibrate expectations and reliance accordingly \parencite{ma_who_2023, vaccaro_when_2024}.

Second, the study found that participants invested less in relational maintenance with the AI-disclosed partner than with the human-framed partner, despite comparable task performance improvements and subjective collaboration experience. This suggests that reproducing the full relational texture of human--human collaboration is not a universal design requirement. For efficiency-focused, task-bounded collaboration, concise, instrumental exchanges may be sufficient or even preferable, as unnecessary social-relational exchanges risk increasing interactional burden without meaningfully supporting the task or user \parencite{roesler_exploring_2024, moore_impact_2022}. Systems designed for such contexts should prioritise clear, information-focused communication over unnecessary social filler. By contrast, social-relational engagement may be more valuable in collaborative learning, co-creative work, or emotionally sensitive contexts such as mental health support or caregiving assistance \parencite{dang_humanai_2025, de_rooij_co-creating_2024, xu_digital_2025, abdollahi_artificial_2023}. In these contexts, such engagement can support user commitment, trust development, and productive collaboration \parencite{venkatesha_murthy_advancing_2026, kolomaznik_role_2024}. The interactional design of the agent collaborator should thus scaffold social-relational exchanges appropriate to the collaboration task and context.

Third, relational scaffolding should be responsive to individual differences. The social-relational effects of partner identity varied with users' AI-related orientation and dispositional traits, indicating that the same relational design may not be equally effective for all users. The interactional layer of the agent collaborator could be designed to gradually adapt based on users' expressed preferences and accumulated interaction history. Self-reported attention allocation offers a further design consideration. Participants who reported allocating more attention to the task than to the partner/interaction perceived the AI-disclosed partner less positively than the human-framed partner, but these differences diminished as attention to the partner/interaction increased. Although these findings do not establish a causal effect, they suggest that relational design should consider how the interface or medium directs and sustains user attention towards the agent collaborator. Where social-relational engagement is desirable, design features could make the agent collaborator's contributions and social presence more salient without unnecessarily distracting from the task. Therefore, personalised relational scaffolding could adapt to both who the user is and how the user engages with the agent collaborator. 

Finally, an important caveat applies to the moderation findings. Although some perceptual disadvantages from AI identity disclosure appeared to reverse at very high levels of positive attitudes towards AI, LLM usage satisfaction, or attention allocation, these reversals should not be treated as design targets. Design that seeks to maximise positive perceptions of the agent risks manipulating users and undermining their autonomy \parencite{kirk_why_2025}. These findings are better understood as identifying conditions under which users may be more receptive to the agent collaborator, informing adaptive user support rather than prescribing perceptual manipulation.

\section{Conclusion}
This study investigated human collaboration with an LLM-powered chatbot, presented as a transparently disclosed AI partner or as a purported human partner, in the NASA Moon Survival Task. Participants in the AI condition engaged in less relational maintenance than those in the human condition, while task-relevant collaborative behaviours did not differ significantly by partner identity (AI vs. human). No significant differences emerged in task performance improvements or subjective collaboration experience, both with substantial Bayesian support for the null effects of partner identity. The overall effect of partner identity on perceptions of the partner was also not significant. There was substantial Bayesian evidence for null effects on trust, perceived closeness, and perceived competence, while evidence for perceived warmth remained ambiguous. Exploratory moderation analyses further suggested that the social-relational effects of partner identity varied with users' AI-related orientation, agreeableness, and self-reported attention allocation. These findings suggest that partner identity selectively influences the social-relational aspects of collaboration without necessarily altering its functional outcomes or subjective experience. More broadly, they support an understanding of AI--human categorisation as an interpretive frame through which users engage with agent collaborators. For the design of agent collaborators, the findings highlight the importance of transparent identity disclosure and adapting relational scaffolding to the collaboration context and individual users.

\section*{Acknowledgements}
The authors thank all participants recruited through Prolific for their time and effort in participating in this study. Participant compensation was supported by the Dyson School of Design Engineering, Imperial College London. The API costs associated with running the chatbots using \textit{gpt-5-chat-latest} were covered by credits awarded through the OpenAI Researcher Access Program. The chatbot backend was hosted on Google Cloud using credits awarded through the Google Cloud Research Credits Program. These sources of support played no role in the study design, data collection, analysis, interpretation, or manuscript writing.

\section*{Declaration of competing interest}
The authors declare no competing interests.

\section*{Data and code availability}
The supplementary material, chatbot implementation code, and data analysis code are available on Figshare: \url{https://figshare.com/s/d6c0731f54bb181cb174}. To illustrate the structure and content of the dialogue corpus, two anonymised example chat logs are provided at: \url{https://figshare.com/s/df5cc06c05bd66092de4}. Apart from these examples, the study dataset, including the dialogue corpus, is not currently publicly available, as further analyses using these data are ongoing. After all planned analyses have been completed, an anonymised version of the dataset will be made publicly available in accordance with institutional ethics approval and participants' informed consent.

\section*{Declaration of generative AI and AI-assisted technologies}
During the preparation of this work, ChatGPT (OpenAI, \url{https://chatgpt.com}) was used by the first author during chatbot development to assist with code development and debugging. All code was reviewed by two computer scientists (co-authors of this study), and the system was stress-tested before deployment. The authors take full responsibility for the system implementation.

\printbibliography

\end{document}